\documentclass[conference]{IEEEtran}
\IEEEoverridecommandlockouts
\usepackage[T1]{fontenc}
\usepackage{cite}
\usepackage{amsmath,amssymb,amsfonts}
\usepackage{amsmath,amsthm,amssymb,mathtools}

\usepackage{graphicx}
\usepackage{textcomp}
\usepackage{xcolor}
\usepackage[draft]{changes}
\usepackage{algorithm}
\usepackage[utf8]{inputenc}
\usepackage{algpseudocode}
\usepackage{array}
\usepackage[caption=false,font=normalsize,labelfont=sf,textfont=sf]{subfig}
\usepackage{textcomp}
\usepackage{stfloats}
\usepackage{url}
\usepackage{verbatim}
\usepackage{graphicx}
\usepackage{cite}
\usepackage{acronym}
\usepackage{physics}
\newtheorem{theorem}{Theorem}
\newtheorem{lemma}{Lemma}
\newtheorem{proposition}{Proposition}

\newacro{QNT}{Quantum network tomography}
\newacro{FIM}{Fisher information matrix}
\newacro{QFIM}{quantum Fisher information matrix}
\newacro{QFI}{quantum Fisher information}
\newacro{CNOT}{controlled NOT}
\newacro{CRB}{Cramér-Rao bound}
\newacro{QCRB}{quantum Cramér-Rao bound}
\newacro{MLE}{maximum likelihood estimator}
\newacro{BSM}{Bell state measurement}
\newacro{SPAM}{state preparation and measurement}
\newacro{MSE}{mean squared error}
\newacro{DFS}{depth first search}
\newacro{BFS}{breadth first search}
\newacro{MCF}{minimum cost flow}
\newacro{ILP}{integer linear program}

\def\BibTeX{{\rm B\kern-.05em{\sc i\kern-.025em b}\kern-.08em
    T\kern-.1667em\lower.7ex\hbox{E}\kern-.125emX}}
\begin{document}
\bstctlcite{IEEEexample:BSTcontrol}

\title{Non-idealities and Multiparameter Estimation in Quantum Network Tomography
\thanks{This work was supported by Research Ireland grant 21/US-C2C/3750 for CoQREATE (Convergent Quantum REsearch Alliance in Telecommunications), CONNECT-2 grant 13/RC/2077\_P2, and by the NSF-ERC Center for Quantum Networks grant EEC-1941583.}
}

\author{\IEEEauthorblockN{Athira Kalavampara Raghunadhan\textsuperscript{1},  Matheus Guedes De Andrade\textsuperscript{2}, Don Towsley\textsuperscript{2}, Indrakshi Dey\textsuperscript{3},\\   Daniel Kilper\textsuperscript{1}, Nicola Marchetti\textsuperscript{1} }
\\
\IEEEauthorblockA{\textsuperscript{1}CONNECT Research Centre, School of Engineering, Trinity College Dublin, Ireland}
\IEEEauthorblockA{\textsuperscript{2}Manning College of Information and Computer Science, University of Massachusetts, Amherst, USA}
\IEEEauthorblockA{\textsuperscript{3}Walton Institute, South East Technological University, Waterford, Ireland}}

\maketitle
\begin{abstract}
%150-250 words
Quantum network tomography (QNT) estimates internal network parameters from measurements at accessible monitor nodes. Imperfect Bell state measurements (BSMs), memory decoherence, and heralded link loss complicate this task. We generalize cyclic and linear probes to arbitrary-length monitor-to-monitor paths and prove that $2L-1$ probe configurations globally identify $L$ link parameters and $L-1$ intermediate-node swapping BSM parameters when the memory decoherence decay factors are known. For $L\geq2$, the probe set uses $L-1$ additional locally prepared entangled pairs. The single-link case uses local measurements of a directly generated pair. We develop a two-step protocol for monitors with different calibrated memory rates and intermediate nodes with a common unknown rate. Two heralded completion times of an eligible probe identify the intermediate-node rate, and classical randomization controls the effective exposure of subsequent probe measurements. Link generation success probabilities are identifiable from heralded success statistics. We derive maximum likelihood estimators and Fisher information expressions that account for calibrated readout. Numerical benchmarks characterize the effects of noise, loss, and path length on estimation precision and compare empirical mean squared errors with Cramér--Rao bounds. For the 54-node, 64-link SURFnet Core topology, two monitors suffice for complete link coverage. Under the benchmark assumptions, increasing the monitor count from two to six reduces nominal link uses by approximately 53\% and the average link Cramér--Rao bound by a factor of 3.39.
\end{abstract}


\section{Introduction}

\IEEEPARstart{Q}{uantum} networks aim to distribute quantum states reliably across multiple interconnected quantum links \cite{wehner2018, pant2019routing}. Therefore, characterizing these links is essential for identifying sources of error, assessing their impact on
end-to-end quantum communication, and supporting network  management and entanglement routing decisions  \cite{pant2019routing,kumar2025routing}. Direct characterization of every individual link becomes impractical as the network grows and infeasible when internal nodes lack measurement access. \ac{QNT} provides a framework for estimating the parameters of quantum links from end-to-end measurement data~\cite{de2023characterization,de2022quantum,de2024quantum}. It addresses the link characterization problem by distributing carefully chosen probe states through the network and using measurements at monitor nodes~\cite{raghunadhan2024optimal, raghunadhan2026optimization} to infer properties of the underlying links.

QNT is motivated by classical network tomography, which aims to infer internal network characteristics from end-to-end measurements \cite{he2021network,vardi1996,castro2004}. In classical network tomography, the identifiability of individual link metrics from end-to-end path measurements and the associated monitor placement problem have been extensively investigated \cite{ma2013identifiability,ma2014identifiability, ma2014monitor}. Although \ac{QNT} has similar objectives, its measurement statistics additionally depend on quantum state distribution, intermediate quantum operations, and the measurements performed at monitor nodes. These differences introduce additional challenges in probe design and parameter identifiability.

The probe design for \ac{QNT} is intrinsically dependent on the network topology, because the route of each probe determines which link parameters and intermediate operations contribute to its measurement statistics. A probe over a single link provides direct information about that link. A probe over a multi-link path depends on a combination of the parameters associated with all links and operations along that path. Therefore, the topology of the network and the design of the probing scheme determine whether the unknown link parameters can be identified and how accurately they can be estimated~\cite{raghunadhan2026optimization}.

Beyond QNT, quantum network benchmarking has been proposed to characterize the noise affecting quantum communication links by adapting randomized benchmarking techniques to network settings \cite{helsen2023benchmarking}. While network benchmarking estimates effective channel fidelity, QNT focuses on recovering individual internal network parameters from measurements at accessible monitor nodes.

Most existing \ac{QNT} models consider idealized network operations \cite{optimalqnt, raghunadhan2026optimization, raghunadhan2024optimal}, assuming that errors arise only from link communication. In this case, link error parameters are unknowns to be estimated, while the quantum operations performed by the nodes for quantum communication, such as quantum gates and measurements, memory storage, and photonic interactions, are assumed to be perfect. Under these assumptions, \ac{QNT} was formulated as an end-to-end link parameter estimation problem, with estimators defined for different network topologies and link-error models~\cite{raghunadhan2026identifiabilityestimationprecisionquantum}, and with their achievable precision characterized by the \ac{QFIM}~\cite{braunstein1994statistical,qfim} and the \ac{QCRB}~\cite{helstrom1967minimum,yu2022quantum}. These results provide useful benchmarks for link estimation, but they omit the operational imperfections present in practical systems.

In realistic quantum networks, several non-idealities affect the data obtained from network probes, including imperfect \acp{BSM}, memory decoherence, and loss \cite{briegel1998,dur1999, li2021cutoffs, coutinho2022robustness}. These effects introduce additional unknown parameters that can become coupled with the link parameters in the observed measurement statistics, transforming the tomography task into a multiparameter estimation problem encompassing both link- and operation-error parameters. This introduces two main challenges. First, the probe set must provide sufficiently distinct parameter dependencies to ensure the identifiability of the unknown parameters. Second, even when identifiability is achieved, accumulated imperfections along a probe path can reduce the information available for estimation, particularly for multi-hop probes.

An important step toward more realistic \ac{QNT} was achieved by extending the framework to general network topologies and explicitly incorporating \ac{SPAM} errors at peripheral monitor nodes into the estimation process \cite{wang2025quantum}. The study also evaluated the robustness of the proposed protocols under photon loss and memory decoherence. However, it only considered loss and memory decoherence in a robustness analysis, without treating their corresponding parameters as additional unknowns to be jointly estimated with the link parameters. On another axis, a method capable of jointly estimating \acp{BSM} and link error parameters in star networks~\cite{raghunadhan2026identifiabilityestimationprecisionquantum} was developed by constructing probes that use linear and quadratic parameter dependencies to achieve parameter identifiability. Quantum loss tomography has also been investigated using quantum capacity regions to infer channel loss in the presence of bit-flip errors \cite{navas2026loss}.

We develop a multiparameter \ac{QNT} framework for arbitrary network topologies that accounts for memory decoherence, heralded link loss, imperfect \acp{BSM}, and link errors in the form of depolarization. Memory decoherence accounts for the time-dependent degradation of successfully generated probe states stored in the nodes, whereas link loss determines whether a probing attempt produces a usable result. The resulting framework enables the study of both identifiability and estimation precision under multiple network non-idealities.

The main contributions of this work are as follows.
\begin{itemize}

\item We generalize the cyclic and standard linear probes of~\cite{raghunadhan2024optimal,optimalqnt} and the modified linear probe of~\cite{raghunadhan2026identifiabilityestimationprecisionquantum} to arbitrary-length monitor-to-monitor paths. The resulting probe sets establish joint global identifiability of link and swapping \ac{BSM} parameters, accounting for imperfections in locally prepared auxiliary entangled states.

\item We develop a sequential entanglement generation protocol with fixed-duration swapping stages and prompt quantum measurement (readout) once the probe state is ready. We apply this protocol to define a two-step probing scheme that allows for parameter identifiability. In the first step, two heralded completion times of an eligible probe identify the common intermediate-node memory decoherence rate. In the second step, we use this rate to control the effective exposure of subsequent probe measurements by classical randomization, what allows identifying link errors and imperfect \acp{BSM}. Heralded success statistics identify link generation success probabilities.

\item We derive closed-form classical \ac{FIM} expressions for joint estimation of link, \ac{BSM}, memory decoherence, and link generation success probability parameters, and analyze the impact of network non-idealities on estimation precision using the corresponding \acp{CRB}~\cite[Ch.~3]{kay1993fundamentals}.

\item We derive \acp{MLE} and evaluate finite-sample performance under a prescribed-exposure benchmark through Monte Carlo simulations.

\item We establish the minimum monitor requirements for complete network link coverage and develop a resource-aware measurement path selection framework. We evaluate network-wide parameter identifiability and estimation precision on the SURFnet Core network using highest-degree monitor placement and compare its performance with a random placement baseline.

\end{itemize}

The remainder of the article is organized as follows. Section~\ref{sec:network_model} introduces the network model.
Section~\ref{subsec:probe_execution} describes the entanglement generation protocol and the two-step probe execution method.
Section~\ref{sec:probe_construction} presents the generalized cyclic and linear probe constructions and discusses how memory decoherence and heralded link loss affect probes.
Section~\ref{sec:parameter_identifiability} establishes parameter identifiability.
Section~\ref{sec:estimation} presents the \acp{MLE} and \acp{FIM}. Section~\ref{numerical analysis} presents the numerical results, including the SURFnet Core evaluation.
Section~\ref{sec:conclusion} concludes the article.

\section{Network Model}\label{sec:network_model}

We model the quantum network as a graph $G = (V,E)$, where $V$ is the set of quantum network nodes and $E$ is the set of quantum links. The nodes of $G$ are equipped with memory qubits and are divided into monitors and intermediate nodes, denoted by the sets $V_M$ and $V_I$, respectively. Intermediate nodes implement entanglement generation services through link-level entanglement generation and entanglement swapping. Monitors can, in addition to the operations performed by intermediate nodes, perform measurements for parameter estimation.

\subsection{Quantum Link Model}

Each link $e_k \in E$ distributes noisy entangled pairs through link-level entanglement generation, pairs which we model as the output of a depolarizing channel~\cite{PhysRevA.80.042330} acting on \mbox{$\ket{\Phi^+} = (\ket{00} + \ket{11})/{\sqrt{2}}$}, yielding Werner states \cite{werner1989quantum, sen2005entanglement, werner2} with parameter $w_k\in(0,1)$,
\begin{equation}
    \rho(w_k)
    =
    w_k\ket{\Phi^+}\!\bra{\Phi^+}
    +
    (1 - w_k)\frac{I_4}{4},
\end{equation}
where $I_4$ is the two-qubit identity operator. The fidelity of $\rho(w_k)$ with respect to the target Bell state $|\Phi^+\rangle$ is given by $F_k=(1 + 3 w_k)/4$.

Link-level entanglement generation through link $e \! \in \! E$ is a probabilistic process that succeeds with probability $q_e$. This probability depends on multiple factors, including the exact link-level entanglement protocol used, the physical properties of the  link, \textit{i.e.}, whether $e$ represents a fiber optic cable or a free-space connection, and hardware imperfections. We do not specify these choices in detail, utilizing $q_e$ as an abstract model for the success probability of generation. Moreover, attempting generation through link $e \in E$ once takes time $t_e$, which also depends, in practice, on the specifics of link-level entanglement generation. Similar to the generation probability, we use $t_e$ as an abstract model for the time required to attempt generation.

\subsection{Entanglement Swapping Model and Node Operations}

Network nodes perform entanglement swapping to create entanglement between non-neighboring nodes through \acp{BSM} on link-level entanglement. We model an imperfect swapping \ac{BSM} at node $v_j$ as an ideal \ac{BSM} followed by a depolarizing channel on one output qubit~\cite{de2024analysis, raghunadhan2026identifiabilityestimationprecisionquantum}. This gives the quantum channel
\begin{equation}\label{eq:noisyBSM}
    \mathcal{B}_{b_j}(\rho)
    =
    (I\otimes \mathcal{D}_{b_j})\circ \mathcal{B}(\rho),
\end{equation}
where \mbox{$\rho: \mathcal{H}^{16} \!\rightarrow\! \mathcal{H}^{16}$} is a four-qubit density operator, \mbox{$\mathcal{B}:\mathcal{H}^{16} \!\to\! \mathcal{H}^{4}$} is the ideal \ac{BSM} channel, $I$ denotes the one-qubit identity channel,
\begin{equation}
    \mathcal{D}_{b_j}(\sigma) = b_j \sigma + (1 - b_j) \frac{I}{2}
\end{equation}
is the one-qubit depolarizing channel with parameter \mbox{$b_j \!\in\! (0, 1]$}, and $\sigma: \mathcal{H}^{2} \!\to\! \mathcal{H}^{2}$ is a one-qubit density operator.

Monitor nodes perform quantum measurements to obtain statistics for parameter estimation. We refer to these quantum measurements as probe readout. We consider local single-qubit $Z$-basis measurements and Bell-basis measurements.
At a monitor $v_j\in V_M$, we assume that the same parameter $b_j\in(0,1]$ characterizes the swapping \acp{BSM} and Bell-basis readout. For probe readout, the depolarizing channel $\mathcal{D}_{b_j}$ acts on one of the measured qubits before an ideal Bell-basis measurement.
We model each local $Z$-basis measurement at monitor $v_j$ as a single-qubit depolarizing channel $\mathcal{D}_{d_j}$, with $d_j\in(0,1]$, followed by an ideal $Z$-basis measurement. We assume that readout noise is independent across monitors and that the monitor parameters $b_j$ and $d_j$ are obtained by local device calibration before \ac{QNT} and treated as known during estimation.

\subsection{Memory Decoherence Model}
\label{memory_decoherence}
Memory decoherence during probabilistic entanglement generation and swapping reduces the fidelity of distributed entangled states and has been extensively studied in quantum repeater networks \cite{dur1999,li2021cutoffs,mantri2025repeaters}. Following \cite{de2024analysis}, we model memory decoherence by a continuous-time depolarizing channel acting on a stored qubit,
\begin{equation}\label{eq:decoherenceChannel}
\mathcal{D}_{e^{-\Gamma_i t}}(\sigma)
=
e^{-\Gamma_i t}\sigma
+
\left(1-e^{-\Gamma_i t}\right)\frac{I}{2},
\end{equation}
where $\Gamma_i$ is the single-qubit memory decoherence rate at node $v_i$, $t$ is the storage time, and $\sigma$ is a qubit density matrix.
We assume that the qubit decoherence rate for every intermediate node is the same, such that $\Gamma_i = \Gamma$ for $v_i \in V_I$, while monitors may have different decoherence rates. These rates are obtained by local device calibration and treated as known during estimation.

When the channel in~\eqref{eq:decoherenceChannel} acts on the qubit at $v_j$ of a Werner state with parameter $w_{ij}$ shared between nodes $v_i$ and $v_j$, the Werner state form is preserved and the output parameter is the initial parameter scaled by $e^{-\Gamma_j t}$:
\begin{equation}\label{eq:wernerDecoherence}
\begin{aligned}
(\mathcal{I}\otimes\mathcal{D}_{e^{-\Gamma_j t}})[\rho(w_{ij})]
&=
w_{ij} e^{-\Gamma_j t}\ket{\Phi^+}\!\bra{\Phi^+} \\
&\quad +
\left(1-w_{ij} e^{-\Gamma_j t}\right)\frac{I_4}{4}.
\end{aligned}
\end{equation}
When the two qubits are stored for times $t_i$ and $t_j$ and decohere independently, the transpose identity for maximally entangled states~\cite[Sec.~3.7]{wilde2013quantum} gives
\begin{equation}\label{eq:transposeTrick}
\begin{aligned}
&(\mathcal{D}_{e^{-\Gamma_i t_i}}\otimes\mathcal{D}_{e^{-\Gamma_j t_j}})[\rho(w_{ij})] \\
&\quad =
(\mathcal{I}\otimes\mathcal{D}_{e^{-(\Gamma_i t_i+\Gamma_j t_j)}})[\rho(w_{ij})].
\end{aligned}
\end{equation}
Combining~\eqref{eq:wernerDecoherence} and~\eqref{eq:transposeTrick} yields
\begin{equation}
\begin{aligned}
&(\mathcal{D}_{e^{-\Gamma_i t_i}}\otimes\mathcal{D}_{e^{-\Gamma_j t_j}})[\rho(w_{ij})] \\
&\quad = \rho\!\left(w_{ij} e^{-(\Gamma_i t_i+\Gamma_j t_j)}\right).
\end{aligned}
\end{equation}

If both qubits are stored for the same time $t_{ij}$, the effective decoherence rate of the pair is
\begin{equation}\label{eq:pairCoherenceFactor}
    \Gamma_{ij} = \Gamma_i + \Gamma_j.
\end{equation}
The corresponding decoherence exponent is
\begin{equation}
    \gamma_{ij} = \Gamma_{ij} t_{ij}.
\end{equation}
Consider the Werner states $\rho(w_{ij}e^{-\gamma_{ij}})$ shared by nodes $v_i$ and $v_j$ and $\rho(w_{jk}e^{-\gamma_{jk}})$ shared by nodes $v_j$ and $v_k$. A \ac{BSM} on the two qubits at $v_j$ swaps the entanglement to produce a Werner state shared by nodes $v_i$ and $v_k$. Using the entanglement swapping relation~\eqref{eq:wernerBSM} in Section \ref{subsec:channel_composition} and the error composition properties in~\cite{de2024analysis}, the resulting state is given by
\begin{equation}
\begin{aligned}
&\mathcal{B}_{b_j}\!\left(
    \rho(w_{ij} e^{-\gamma_{ij}})
    \otimes
    \rho(w_{jk} e^{-\gamma_{jk}})
\right) \\
&\quad = \rho\!\left(w_{ij} w_{jk} b_j e^{-(\gamma_{ij}+\gamma_{jk})}\right).
\end{aligned}
\end{equation}
Thus, the memory decoherence factors combine multiplicatively across entanglement swapping operations.

\subsection{Probing methods}\label{sec:starProbes}

\begin{figure}[t!]
    \centering
    \subfloat[\label{fig0a}]
    {\includegraphics[width=0.4\textwidth]{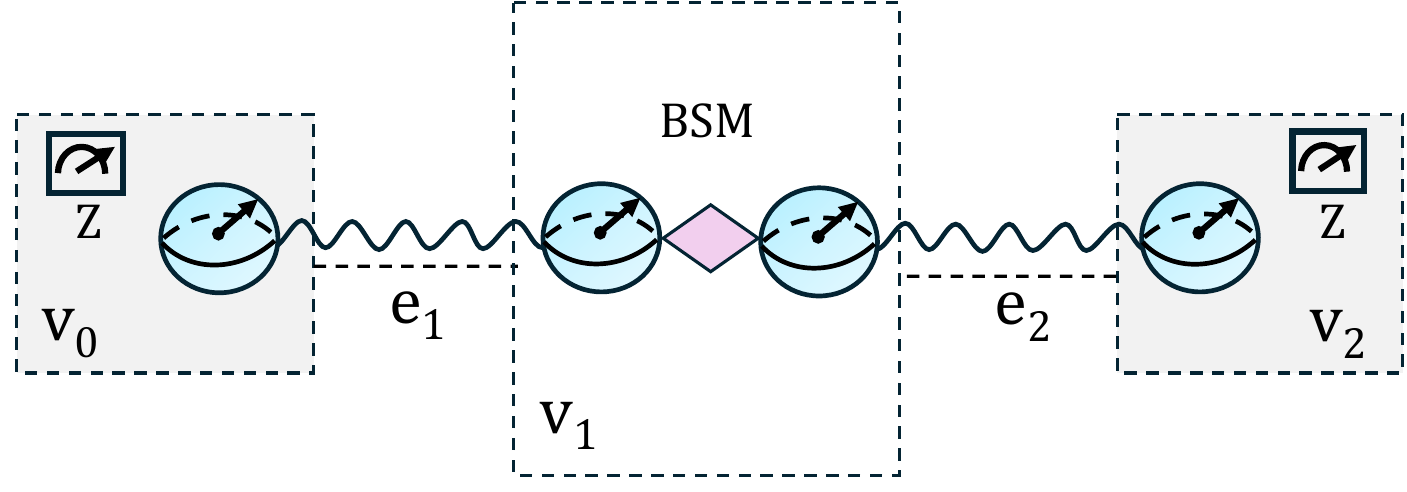}}
    \hfill
    \subfloat[\label{fig1a}]
    {\includegraphics[width=0.4\textwidth]{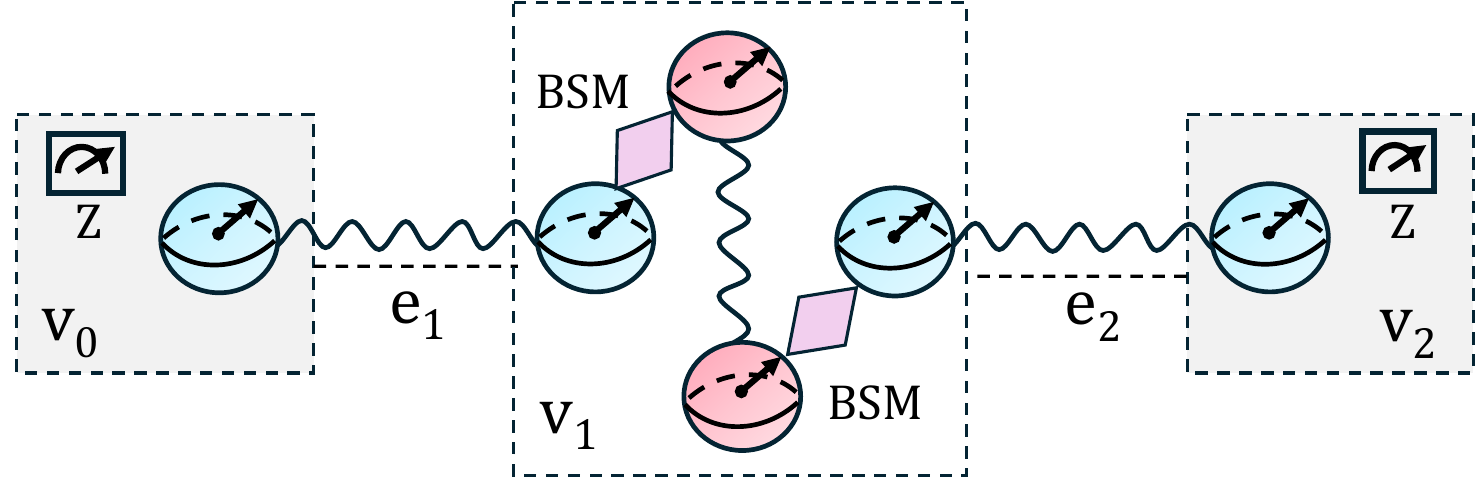}}
    \hfill
    \subfloat[\label{fig1b}]
    {\includegraphics[width=0.4\textwidth]{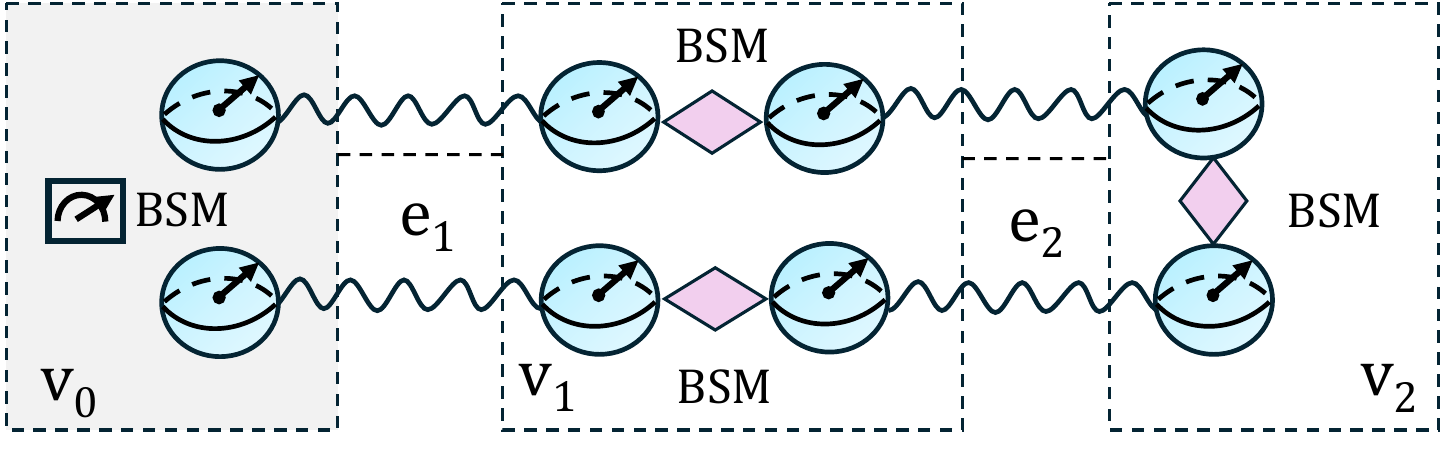}}
    \caption{Schematic illustration of (a) linear probing, (b) modified linear probing using a locally prepared additional entangled pair, and (c) cyclic probing. The \acp{BSM} along the paths are used for swapping. The Bell-basis measurement at $v_0$ in (c) is probe readout.}
    \label{fig0}
\end{figure}

We consider linear and cyclic probing, previously defined for star networks and two-hop paths~\cite{raghunadhan2024optimal,optimalqnt}. Fig.~\ref{fig0} illustrates both methods without memory decoherence.

Linear probing establishes end-to-end entanglement between two monitors through swapping \acp{BSM}, followed by local $Z$-basis measurements at the monitors. For Fig.~\ref{fig0a}, the probe state is $\rho(b_1 w_1 w_2)$.

In cyclic probing, entanglement is extended along a path segment and returned to the initiating monitor through successive swaps. The monitor then performs Bell-basis readout on the two locally available qubits. Each traversed link contributes quadratically to the Werner parameter. For the two-link cyclic probe in Fig.~\ref{fig1b}, the probe state is $\rho(b_1^2 b_2 w_1^2 w_2^2)$, where $b_2$ is the swapping parameter at the outermost node $v_2$ of the probed segment. A linear probe uses two monitors, and a cyclic probe uses one for readout.

Previous work~\cite{raghunadhan2026identifiabilityestimationprecisionquantum} shows that introducing an additional, locally prepared Bell pair gives measurement statistics with a different dependence on swapping errors from those of the standard linear probe. Together with cyclic probes, this modified linear probe supplies an independent relation for parameter recovery. The modified linear probe in Fig.~\ref{fig1a} uses two swapping \acp{BSM} at the intermediate node. With a perfect additional pair it produces $\rho(b_1^2w_1w_2)$ across the two monitors. Imperfections in local pair preparation change this dependence.

To account for these imperfections, we model the locally prepared entangled pairs in modified linear probes as Werner states. Specifically, at the intermediate node $v_j$, the additional entangled pair is the Werner state
\begin{equation}
\label{eq:aux_werner}
    \rho(b_j)
    =
    b_j|\Phi^+\rangle\langle\Phi^+|
    +(1-b_j)\frac{I_4}{4}.
\end{equation}
This modeling choice is motivated by the use of \ac{CNOT} gates in both Bell pair preparation and \acp{BSM}, which may introduce common sources of gate noise. This avoids introducing additional unknown parameters associated with local entangled pair preparation, which could require additional probe designs to ensure
parameter identifiability. Essentially, we assume a common effective depolarizing parameter $b_j$ for both \acp{BSM} and Bell pair preparation at node $v_j$, such that the probe state generated by the modified linear probe is
$\rho(b_1^{3} w_1 w_2)$, with measurement statistics depending cubically on $b_j$ and linearly on the link depolarizing parameters $w_1$ and $w_2$.

\section{Entanglement Generation and Probe Execution}
\label{subsec:probe_execution}

The probe constructions specify the link-level pairs and swapping \acp{BSM} required to generate each two-qubit probe state. These operations determine the link and swapping factors in the absence of memory decoherence. When memories decohere, the same operations can give different probe parameters because probabilistic link generation changes how long and at which nodes the qubits are stored. Our design principle is to control this exposure so that it supplies distinguishable measurement statistics for estimating memory decoherence and can be consistently accounted for in network tomography. We implement this principle using time-multiplexed link generation and sequential entanglement swapping~\cite{rozpedek2018parameter,de2024analysis,jones2016design,van2025entanglement}. Other entanglement distribution protocols can realize the same probe constructions. Nonetheless, their storage times and success records would differ, in general, from the ones exhibited by the sequential protocol we define in this paper. These other protocols would require different estimation methods than the ones we specify for the time-multiplexed sequential protocol and are out of the scope of this work.

\subsection{Time-multiplexed Sequential Entanglement Generation}

Consider an ordered route
\begin{equation}\label{eq:path}
    P=(v_0,v_1,\ldots,v_L),
\end{equation}
with links $e_k=(v_{k-1},v_k)$ for $k=1,\ldots,L$. 
Nodes in $P$ are allowed to repeat in order to form cycles.
For a route with $L\geq 2$, the protocol comprises an \textit{entanglement initialization stage} at $v_0$, \textit{entanglement swapping stages} at $v_1,\ldots,v_{L-2}$, and an \textit{entanglement completion stage} at $v_{L-1}$, for a total of $L$ stages. Stage $k$ attempts link-level entanglement generation over $e_{k+1}$ in a window of maximum duration $W_k$, with up to
\begin{equation}
    \left\lfloor W_k/t_{e_{k+1}}\right\rfloor
\end{equation}
attempts. The attempt cap at extension stage $k$ corresponds to $M_{k+1}$ for link $e_{k+1}$ in the link loss model described in Section~\ref{subsec:loss_model}. Local operations are treated as instantaneous in the timing model.

In the initialization stage, success creates the first pair between $v_0$ and $v_1$. The stage ends on success. On a single-link linear route, both endpoints are monitors and they measure the pair immediately after initialization. That route has only the initialization stage. For longer routes, storage of the first pair begins at initialization success. In each entanglement swapping stage at $v_k$, the pair between $v_0$ and $v_k$ is stored while the pair between $v_k$ and $v_{k + 1}$ is generated. At the first heralded success, a swapping \ac{BSM} extends the stored pair to $v_{k+1}$, and the new pair is stored until the end of the window. The next stage begins once the window elapses. The Werner parameter of each newly generated link pair is independent of the successful slot, and its storage before swapping is assumed negligible. Hence, during sequential entanglement distribution, only one entangled pair decoheres at any point.

The completion stage follows the same generation and swapping rule and ends immediately after the last swapping \ac{BSM}. The last stored pair therefore decoheres for a random duration determined by the successful slot. For a two-link route the completion stage immediately follows initialization. If a stage exhausts its allowed attempts without an accepted pair, the realization is recorded as a heralded generation failure.

\subsection{Two-step probing method}\label{subsec:probing}

Probes are defined for an ordered route $P$, and the sequential entanglement distribution protocol is used to generate probe states. Monitors
measure the completed probe states for parameter estimation.
We propose a two-step probing procedure that uses these rules to enable homogeneous measurement statistics across repeated realizations of a given probe during \ac{QNT}. In the first step, the monitors estimate the common intermediate-node decoherence rate. In the second step, they use that estimate to recover link and swapping \ac{BSM} parameters from measurement statistics, together with link generation success probabilities from the heralded success records.

The entanglement initialization and completion stages follow different timing rules from the intermediate swapping stages to enable controlling how random link-generation times affect memory decoherence.
Ending the initialization stage at the first success avoids a random initial decoherence time after the generation of the first link. Under the common intermediate-node rate assumption, the decohering pair has the same decoherence rate before and after each intermediate swap. Therefore, a fixed swapping window gives a fixed decoherence exposure for the swapping stages. In the completion stage, the final swap moves the output qubits to the monitors immediately after the last link-level entangled pair is generated, and the decoherence time experienced by the entangled pair during the completion stage is random. Since a pair whose qubits are both at monitors generally has a different decoherence rate from a pair shared by a monitor and an intermediate node, waiting until the end of the completion window to measure a probe state can still leave a random decoherence exposure. This random decoherence exposure motivates the two-step probing method.

The first step uses two distinct decoherence exposures to estimate the intermediate-node decoherence rate. This is achieved by realizing probes with a completion window that allows for two link-level generation attempts of the last entangled pair. The monitors measure the probe state promptly and record separate outcomes for success on the first and second attempts. If the last link succeeds with probability one per attempt, the initiating monitor directs the swapping node to discard the first successfully generated link pair before swapping on a chosen fraction of first-step realizations. For these discarded attempts, the existing pair remains stored until the second attempt. Deliberate discards are recorded separately from physical failures so that they do not enter the heralded failure counts used to estimate link loss.

The goal of the second step is to achieve \emph{probe homogeneity}, meaning that repeated realizations of a given probe have the same processed measurement statistics under exact knowledge of the intermediate-node decoherence rate and a common effective decoherence time. Let $W_f$ denote the completion-window duration for a probe $p$, and $\widehat{\Gamma}_p$ the estimated decoherence rate of the pair stored during that window. For second-step probes with a completion stage, the monitors promptly read out probe states and record the completion time $t_i$, measured from the start of the completion window ($0<t_i\leq W_f$), and the measurement outcome of each successful realization $i$. The recorded two-bit outcome is kept with probability
\begin{equation}
    c_i=e^{-\widehat{\Gamma}_p(W_f-t_i)}
\end{equation}
and replaced by an independent uniformly random two-bit string otherwise. The randomization is independent across realizations conditional on the timing records and the rate estimate. Under the stated Werner-state and readout models, this operation gives the measurement statistics of a single-qubit depolarizing channel with parameter $c_i$ applied before readout. With an exact first-step rate estimate, the completion stage contributes the same effective decoherence decay factor to all processed outcomes of a given probe, independent of the corresponding successful attempts of each realization. Oppositely, a finite-sample estimate can leave residual attempt dependence. Probes without a completion stage, such as a single-link linear probe, require no outcome randomization.

The monitors can also use the latest observed completion time $t_{\max}=\max_i t_i$ in a batch of probe realizations as the target effective decoherence time instead of $W_f$. This can reduce the additional post-processing depolarization since $t_{\max} \leq W_f$. We use the fixed window duration $W_f$ throughout the analysis.

\section{Generalized Probe Construction}\label{sec:probe_construction}

Building on the network model introduced in Section~\ref{sec:starProbes}, we generalize the previously defined cyclic and linear probe constructions to arbitrary-length monitor-to-monitor paths. We specify the effective parameters and the probe sets for the two-step procedure in Section~\ref{subsec:probing}. Section~\ref{sec:parameter_identifiability} establishes which network parameters they identify.

\subsection{Channel Composition and Effective Probe Parameters}
\label{subsec:channel_composition}

Under the depolarizing noise model, the composition of two depolarizing channels with parameters $a$ and $b$ satisfies
\begin{equation}
\mathcal{D}_{a}\circ\mathcal{D}_{b}
=
\mathcal{D}_{ab}.
\end{equation}
Similarly, ideal entanglement swapping between two Werner states with parameters $w_1$ and $w_2$ produces a Werner state with parameter $w_1w_2$. When the BSM is imperfect and characterized by a depolarizing parameter $b_j$, following~\eqref{eq:noisyBSM}, the resulting state is given by
\begin{equation}\label{eq:wernerBSM}
    \mathcal{B}_{b_j}
    \left(\rho(w_1)\otimes\rho(w_2)\right)
    =
    \rho(w_1w_2b_j).
\end{equation}
Therefore, successive entanglement swapping operations preserve the Werner state form, while the parameters associated with the constituent entangled states and imperfect BSMs combine multiplicatively.

We refer to the Werner parameter of the resulting probe state as the effective probe parameter. This parameter captures the combined contributions of the link parameters, swapping \ac{BSM} parameters, and locally prepared additional Werner states involved in probe construction. Memory decoherence introduces an additional multiplicative factor, whereas heralded link loss affects the probability of successfully generating the probe state rather than its effective parameter.

Let $f_p(\boldsymbol{\alpha})$ denote the effective probe parameter of probe $p$ in the absence of memory decoherence, where $\boldsymbol{\alpha}=(\mathbf{w},\mathbf{b})$ contains the
link and \ac{BSM} parameters. In general,
\begin{equation}\label{eq:effecParam}
    f_p(\boldsymbol{\alpha}) = \prod_{e_k\in\mathcal{E}_p}w_k^{a_{p,k}} \prod_{v_j\in\mathcal{V}_p}b_j^{c_{p,j}},
\end{equation}
where $\mathcal{E}_p$ denotes the set of links used by probe $p$, $\mathcal{V}_p$ denotes the nodes at which swapping or auxiliary state preparation is performed, and $a_{p,k}$ and $c_{p,j}$ denote the corresponding parameter multiplicities. Specifically, $a_{p,k}$ denotes the number of entangled pairs distributed over link $e_k\in\mathcal{E}_p$, while $c_{p,j}$ denotes the total number of imperfect BSM operations and locally prepared additional entangled pairs associated with node $v_j\in\mathcal{V}_p$ during probe construction. The noisy \ac{BSM} factor of a swapping operation at a monitor is known from local device calibration.

The quantum measurements at the monitors, referred to as probe readout, contribute an additional factor. In the absence of memory decoherence and outcome randomization, the measurement statistics are equivalent to those of ideal readout on a Werner state with effective observed parameter $\kappa_p f_p(\boldsymbol{\alpha})$. For a cyclic probe measured at monitor $v_m$, $\kappa_p=b_m$. For a linear probe measured at monitors $v_j$ and $v_k$, $\kappa_p=d_jd_k$ because the two local readout errors are independent. 

\begin{figure*}
    \centering
    \includegraphics[width=0.9\textwidth]{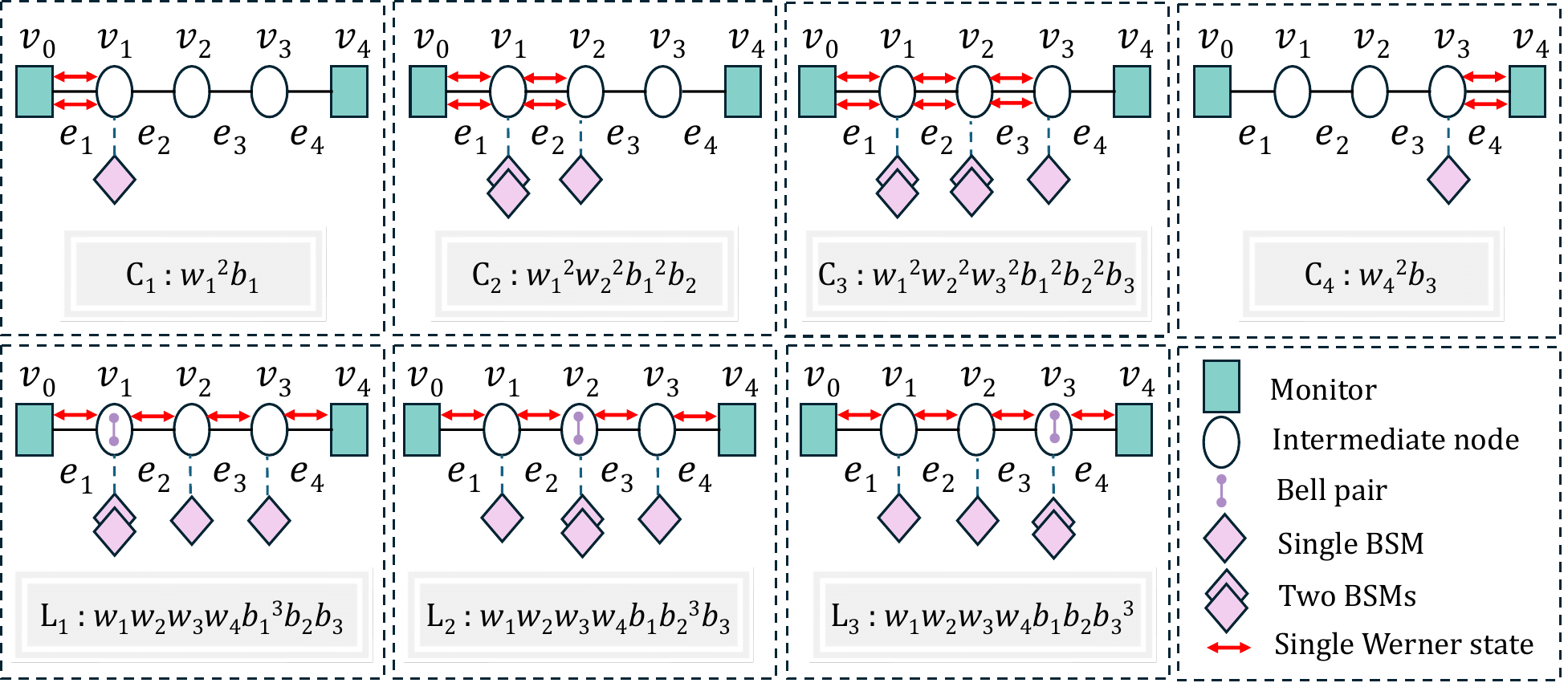}
    \caption{Cyclic and linear probe constructions for a four-link monitor-to-monitor path. Cyclic probes $C_1$, $C_2$, and $C_3$ are generated over successive path segments starting from monitor $v_0$, while $C_4$ is generated from monitor $v_4$. Linear probes $L_1$, $L_2$, and $L_3$ traverse the complete path, each using one locally prepared additional Werner state at a different intermediate node. The indicated Werner parameters are for the generated states before memory decoherence and monitor readout are included.}
    \label{figprobes}
\end{figure*}

\subsection{General probing methods}
\label{subsec:general_probing_methods}

Consider an arbitrary monitor-to-monitor path $P$ following~\eqref{eq:path},
consisting of $L$ links, where $v_0$ and $v_L$ are monitors and $v_1,\ldots,v_{L-1}$ are intermediate nodes. The corresponding unknown parameter vector is
\begin{equation}
\boldsymbol{\alpha}_P
=
(w_1,\ldots,w_L,b_1,\ldots,b_{L-1}),
\end{equation}
which contains $2L-1$ unknown parameters. For $L\geq2$, we construct the probe set
\begin{equation}\label{eq:probeSet}
    \mathcal{P}_P = \{C_r: r=1,\ldots,L\} \cup \{L_r: r = 1,\ldots, L-1\}
\end{equation}
consisting of $L$ cyclic probes $\{C_r\}$ and $L - 1$ linear probes $\{L_r\}$, such that $|\mathcal{P}_P|$ equals the number of unknown link and \ac{BSM} parameters. Given a path $P$, we refer to the probe set $\mathcal{P}_P$ as the probe set over $P$.

The first cyclic probe, $C_1$, is a single-link probe initiated from monitor $v_0$. It traverses link $e_1$ twice and involves one swapping \ac{BSM} at $v_1$, yielding
\begin{equation}
    f_{C_1}(\alpha_P)=w_1^2b_1.
    \label{eq:cyclic_first}
\end{equation}
For $r=2,\ldots,L-1$, the $r$-th cyclic probe, $C_r$, is constructed over the path segment $(v_0,\ldots,v_r)$, comprising the first $r$ links of the monitor-to-monitor path. In this construction, each traversed link is used twice, swapping \acp{BSM} are performed twice at each of $v_1,\ldots,v_{r-1}$ and once at the outermost node $v_r$ of the probed segment. The final probe state is local to $v_0$. The corresponding
effective parameter is
\begin{equation}
    f_{C_r}(\alpha_P)
    =
    \left(\prod_{k=1}^{r} w_k^2\right)
    \left(\prod_{j=1}^{r-1} b_j^2\right)b_r,
    \text{ for }r=2,\ldots,L-1.
\label{eq:cyclic_general}
\end{equation}
The final cyclic probe, $C_L$, is a single-link probe initiated from the opposite endpoint monitor $v_L$. It traverses link $e_L$ twice and involves one swapping \ac{BSM} at $v_{L-1}$, giving
\begin{equation}
    f_{C_L}=w_L^2b_{L-1}.
    \label{eq:cyclic_last}
\end{equation}

For a cyclic probe initiated at monitor $v_m$, the two output qubits are local to $v_m$ and measured by Bell-basis readout. The calibrated readout factor is $b_m$, with $m=L$ for $C_L$ and $m=0$ for the other cyclic probes in~\eqref{eq:probeSet}.

For a directly monitored single link $e_k=(v_j,v_l)$, we use $\mathcal{P}_P=\{L_{\mathrm{dir}}\}$, where $L_{\mathrm{dir}}$ consists of a single shared Werner state with parameter $f_{L_{\mathrm{dir}}}=w_k$ and local $Z$-basis measurements at the two endpoints. Alternatively, a direct cyclic probe $C_{\mathrm{dir}}$ initiated at $v_j$ uses the link twice, one swapping \ac{BSM} at $v_l$, and a Bell-basis measurement at $v_j$. Its effective probe parameter without memory decoherence is $f_{C_{\mathrm{dir}}}=w_k^2 b_l$, where $b_l$ is known.

For linear probing, each probe traverses the entire $L$-link monitor-to-monitor path and uses one locally prepared additional Werner state at a selected intermediate node. Specifically, for $r=1,\ldots,L-1$, the $r$-th linear probe, $L_r$, introduces the additional locally prepared Werner state at node $v_r$, where two swapping \acp{BSM} are performed, while each remaining intermediate node performs one. Since the additional pair used at $v_r$ follows~\eqref{eq:aux_werner}, and the \acp{BSM} at node $v_r$ are characterized by the same parameter $b_r$, their combined parameter contribution is $b_r^3$. Thus, the corresponding effective parameter for the $r$-th linear probe is
\begin{equation}
f_{L_r}(\alpha_P)
=
\left(\prod_{k=1}^{L} w_k\right)
\left(\prod_{j=1}^{L-1} b_j\right)b_r^2,
\text{ for } r=1,\ldots,L-1.
\label{eq:linear_general}
\end{equation}
The $L-1$ linear probes differ in the location of the additional entangled pair, yielding distinct dependencies on the intermediate node \ac{BSM} parameters.

Linear probes generate Werner states shared between two monitors. The monitors independently perform local $Z$-basis readout. As previously stated, the combined calibrated measurement error factor is $d_jd_k$ at endpoint monitors $v_j$ and $v_k$.

As an illustrative example, Fig.~\ref{figprobes} shows the probe constructions for a four-link monitor-to-monitor path. In this case, $L=4$, giving seven unknown parameters and correspondingly, seven probe configurations comprising four cyclic probes and three linear probes.

\subsection{Effective probe parameters under Memory Decoherence}
\label{subsec:probe_memory}

\begin{figure*}[t!]
    \centering
    \subfloat[\label{fig2a}]
    {\includegraphics[width=0.345\textwidth]{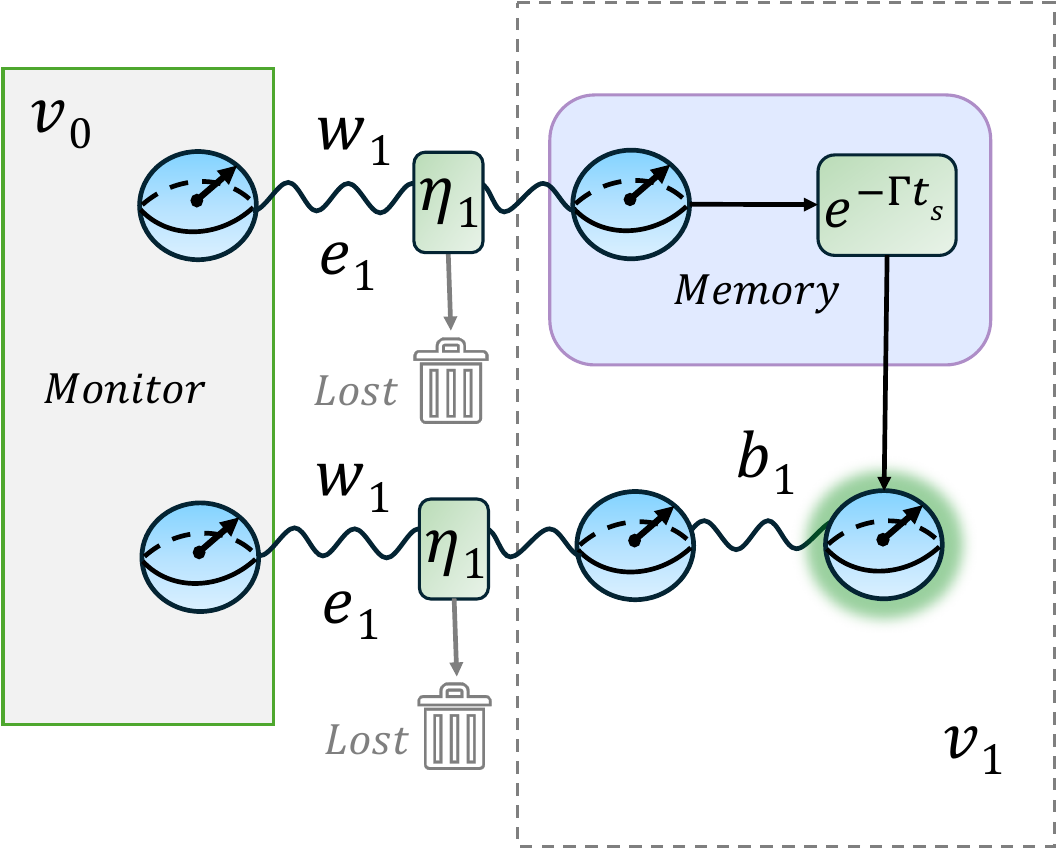}}
    \hspace{0.2cm}
    \subfloat[\label{fig2b}]
    {\includegraphics[width=0.6\textwidth]{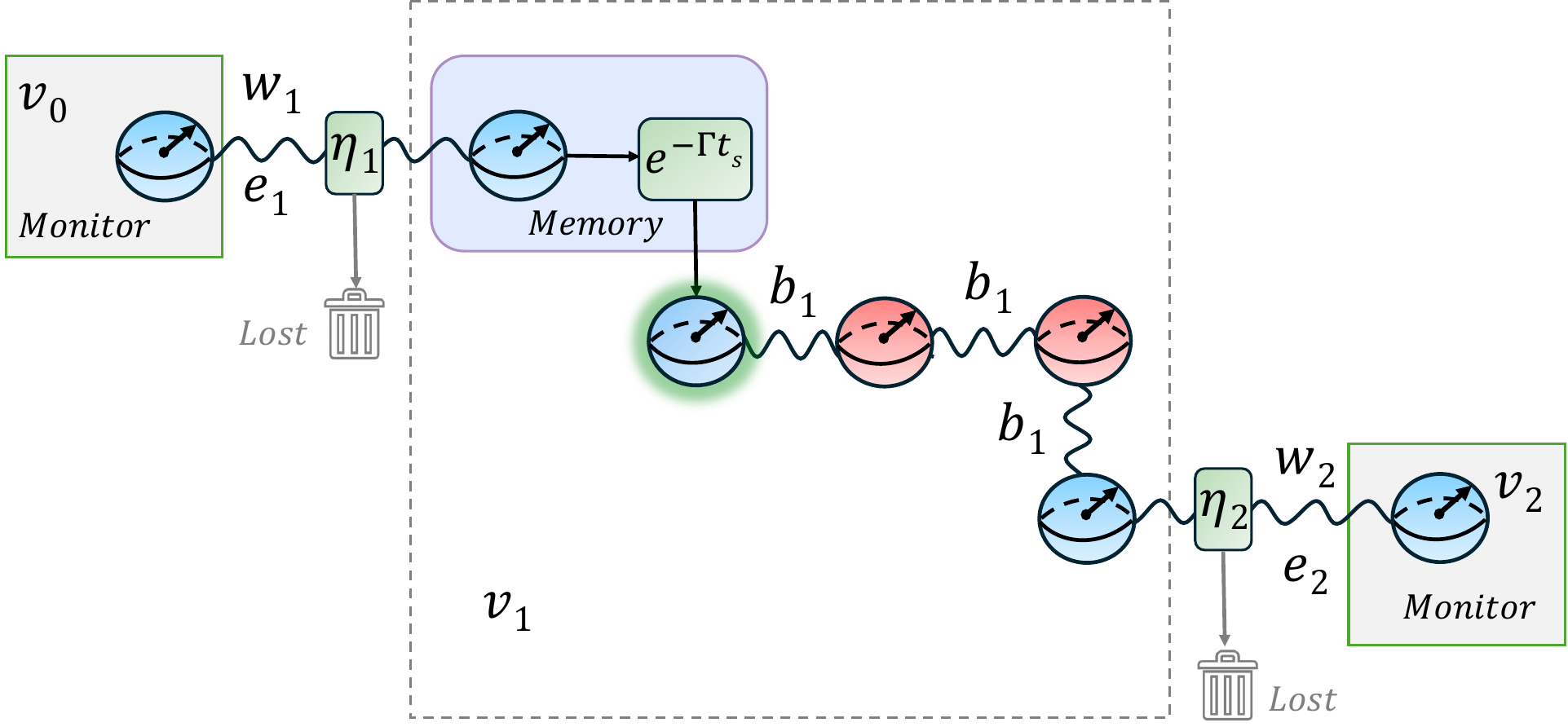}}
   \caption{Schematic probe generation with heralded link loss and memory decoherence. (a) One-hop cyclic probe on $e_1$ with a swapping \ac{BSM} at $v_1$. (b) Modified linear probe on the two-link path $v_0,v_1,v_2$, with an additional Werner state and two swapping \acp{BSM} at $v_1$. The stored pair decoheres while the next link pair is generated. The diagrams show the swapping operations and omit the monitor-side memory factor, the final readout, and the classical randomization.}
   \label{fig1}
\end{figure*}

For a probe $p$, we apply the protocol of Section~\ref{subsec:probe_execution} to its ordered route, including the return segments for a cyclic probe. Let $m(p)$ denote the initiating monitor index. During the intermediate swapping stages and before the completion swap, the stored pair has effective decoherence rate $\Gamma_p=\Gamma_{m(p)}+\Gamma$. For the cyclic probe on a directly monitored link, that rate is the sum of the two known monitor rates. Let $\widehat{\Gamma}_p$ denote the corresponding estimated decoherence rate used for randomization.
% which substitutes $\widehat{\Gamma}$ for $\Gamma$ where applicable.

In an intermediate swapping stage of duration $W_k$, the stored pair has the same effective rate before and after the swap. Its decoherence decay factor is therefore
\begin{equation}\label{eq:window_decoherence}
    e^{-\Gamma_p t_s}e^{-\Gamma_p(W_k-t_s)}=e^{-\Gamma_p W_k},
\end{equation}
where $t_s$ is the time of the swap measured from the beginning of that stage. The product of these decoherence decay factors follows from the Werner-state and swapping relations in Sections~\ref{memory_decoherence} and~\ref{subsec:channel_composition}. The additional pairs used by linear probes are prepared on demand and immediately consumed in swapping, so their storage is negligible.

For the $i$-th successful realization of a probe with a completion stage, this stage contributes $t_i$ of physical storage. Let $\tau_{p,i}=S_p+t_i$, where $S_p$ is the sum of the intermediate swapping window durations along the probe route. Before readout, the state is $\rho(\theta_{p,i})$ with
\begin{equation}\label{fp_p}
    \theta_{p,i}=f_p(\boldsymbol{\alpha})e^{-\Gamma_p\tau_{p,i}}.
\end{equation}
The effective observed parameter after any outcome randomization is
\begin{equation}\label{eq:effectiveObservedParameter}
    \xi_{p,i}=\kappa_p c_i\theta_{p,i},
\end{equation}
where $\kappa_p$ is the quantum-measurement factor defined in Section~\ref{subsec:channel_composition}. Depolarizing channels are covariant under the Pauli corrections of teleportation~\cite[Eq.~(9)]{pirandola2017limits}. The corresponding swapping corrections map Bell outcomes to Bell outcomes and act as known bit flips on $Z$-basis outcomes. They can be applied to the recorded outcomes using the entanglement swapping heralding bits. We include heralding delays before swapping in the corresponding stage durations and assume negligible storage between completion and readout.

In the second probing step, with an exact first-step rate estimate, the randomization gives the effective observed parameter $\xi_p=\kappa_p f_p(\boldsymbol{\alpha})e^{-\Gamma_p T_p}$ at the prescribed effective decoherence exposure
\begin{equation}\label{eq:effectiveDecoherenceTime2}
    T_p=S_p+W_f.
\end{equation}
For a finite-sample estimate, the measurement model retains the individual times and applied factors in~\eqref{eq:effectiveObservedParameter}. With prompt measurements, the single-link linear probe instead has $\tau_{p,i}=T_p=0$ and $c_i=1$. Its effective observed parameter is $d_jd_k w_k$.

In the first probing step, there is no outcome randomization, so $c_i=1$. The two labeled success classes $p_1$ and $p_2$ of the same first-step probe $p_\star$ have exposures
\begin{equation}\label{eq:effectiveDecoherenceTime1}
    T_{p_j}=S_{p_\star}+j t_\star,\qquad j\in\{1,2\},
\end{equation}
where $t_\star$ is the duration of one link-level attempt in the completion stage. For a cyclic probe over one physical link, $S_{p_\star}=0$.

\subsection{Two-step Probing Sets}\label{sec:probingSets}

We now specify probe sets $\mathcal{P}_P^{(1)}$ and $\mathcal{P}_P^{(2)}$ for the two probing steps.
For the first step, choose any probe $p_\star\in\mathcal{P}_P$ whose two completion classes have distinct storage times for a pair shared by a monitor and an intermediate node. The first-step probe set $\mathcal{P}_P^{(1)}=\{p_1,p_2\}$ comprises those two classes, with measurement statistics determined by the selected configuration. On paths with $L\geq2$ and no internal monitors, all the cyclic and linear probes satisfy this timing condition. Direct single-link probes between two monitors have no sensitivity to $\Gamma$. One such probe $p_\star$ suffices to estimate a common network-wide intermediate-node rate.
For the second step, we use $\mathcal{P}_P^{(2)}=\mathcal{P}_P$.

\subsection{Link Loss Model}
\label{subsec:loss_model}

Unlike channel noise, \ac{BSM} imperfections, and memory decoherence, which affect the fidelity of a successfully generated probe state, link loss can prevent a probe attempt from producing a usable quantum state. We therefore model link loss through a heralded framework, in which each probe attempt either succeeds and produces a measurable state or fails with a heralded erasure outcome.

In the second step, let $M_k$ denote the known number of attempts allowed for each use of link $e_k$ and $q_k=q_{e_k}$ the per-attempt success probability. Assuming independent attempts, the probability of producing a pair within one such window is
\begin{equation}
    \eta_k=1-(1-q_k)^{M_k}.
    \label{eq:link_success}
\end{equation}
With independent windows, the probability of successful probe generation is
\begin{equation}
    s_p=\prod_{e_k\in\mathcal{E}_p}\eta_k^{r_{p,k}},
    \label{eq:probe_success}
\end{equation}
where $r_{p,k}$ is the number of pairs required over link $e_k$ by probe $p$. Local pair preparation, swapping, and readout introduce no additional heralded failures in this model. 

The completion window in the first step has its own attempt cap. Conditional on reaching completion, the first and second slot success probabilities are $q_\star$ and $(1-q_\star)q_\star$, where $q_\star$ is the success probability per attempt on the last link and $0 < q_\star \leq 1$. For $q_\star=1$, deliberate first-slot discard with probability $r\in(0,1)$ gives success-class probabilities $1-r$ and $r$. The first-step records are kept separately from the second-step heralded success and failure counts. For $L_{\mathrm{dir}}$ on link $e_k$, only one successful link generation is needed, so $s_{L_{\mathrm{dir}}}=\eta_k$.

\section{Parameter Identifiability}\label{sec:parameter_identifiability}

We establish identifiability with the probing methods of Section~\ref{sec:probe_construction}, culminating in the network result in Theorem~\ref{thm:qnt_identifiability}.

\subsection{Link and BSM Parameters}
\label{subsec:link_bsm_identifiability}

\begin{theorem}
\label{thm:path_identifiability}
For a monitor-to-monitor path $P$ with $L\geq1$ links and no internal monitors, assume that every probe in $\mathcal{P}_P^{(2)}$ has positive success probability.
The link and swapping \ac{BSM} parameters $\boldsymbol{\alpha}_P$ are globally identifiable from the measurement distributions of $\mathcal{P}_P^{(2)}$ in the absence of memory decoherence. 
\end{theorem}

\begin{proof}
See Appendix~\ref{app:proof_path_identifiability}.
\end{proof}

In the presence of decoherence with known memory rates, dividing the effective observed parameters by the known decoherence decay factors allows applying the same recovery relations for $\boldsymbol{\alpha}_P$ presented in the proof of Theorem~\ref{thm:path_identifiability}.

\subsection{Identifiability under Link Noise, Imperfect BSMs, and Memory Decoherence}
\label{subsec:decoherence_identifiability}

We extend Theorem~\ref{thm:path_identifiability} to the common unknown intermediate-node memory decoherence rate $\Gamma$ by using the first-step probe set $\mathcal{P}_P^{(1)}$ to estimate this rate.
The combined set of probe settings is
\begin{equation}
\mathcal{P}_P^\star =
\mathcal{P}_P^{(1)} \cup \mathcal{P}_P^{(2)}.
\label{eq:path_probe_set_star}
\end{equation}

\begin{theorem}[Identifiability with a common memory decoherence rate]
\label{thm:decoherence_identifiability}
Consider a path $P$ as in Theorem~\ref{thm:path_identifiability} and define
\begin{equation}
\boldsymbol{\beta}_P = (\boldsymbol{\alpha}_P,\Gamma).
\label{betap}
\end{equation}
Under the memory model of Section~\ref{subsec:probe_memory}, assume that the monitor memory rates are known and that both success classes $p_1$ and $p_2$ of an eligible probe $p_\star$ in Section~\ref{sec:probingSets} have positive probability. Then $\boldsymbol{\beta}_P$ is globally identifiable from the measurement distributions associated with $\mathcal{P}_P^\star$, conditioned on the first-step success classes and the recorded second-step timing and randomization.
\end{theorem}

\begin{proof}
See Appendix~\ref{app:proof_decoherence_identifiability}.
\end{proof}

\subsection{Identifiability of Link Loss Parameters}
\label{subsec:loss_identifiability}

For $L\geq2$, the heralded success statistics of the cyclic probes determine the second-step link success probabilities. The linear probes supply further observations with success probability $s_{L_r}=\prod_{k=1}^{L}\eta_k$ for a joint estimator. For $L=1$, the direct linear probe has success probability $\eta_1$.

\begin{theorem}[Link loss identifiability]
\label{thm:loss_identifiability}
For a path $P$ as in Theorem~\ref{thm:path_identifiability}, let
\begin{equation}
\boldsymbol{\eta}_P=(\eta_1,\ldots,\eta_L)
\label{eq:svec}
\end{equation}
denote the second-step link success probabilities, with $\eta_k\in(0,1]$. Under the link loss model of Section~\ref{subsec:loss_model}, $\boldsymbol{\eta}_P$ is globally identifiable from heralded success statistics of the cyclic probes in $\mathcal{P}_P^{(2)}$ for $L\geq 2$ and of the direct linear probe for $L=1$, independently of link depolarization, swapping \ac{BSM} errors, and memory decoherence.
\end{theorem}

\begin{proof}
See Appendix~\ref{app:proof_loss_identifiability}.
\end{proof}

The per-attempt success probabilities then follow from~\eqref{eq:link_success} using the known second-step caps $M_k$, what yields
\begin{equation}
q_k=1-(1-\eta_k)^{1/M_k}.
\label{eq:individual_success}
\end{equation}

\subsection{QNT identifiability}

We now combine the path results to establish network-wide identifiability. For a set $\Pi$ of selected paths, let
\begin{equation}
\mathcal{P}_{\Pi}^{\star}=\bigcup_{P\in\Pi}\mathcal{P}_P^\star
\label{eq:network_probe_set_star}
\end{equation}
denote their combined probe settings. When the intermediate-node rate is common across the network, the same first-step classes can be used for all paths.

\begin{theorem}
\label{thm:qnt_identifiability}
Let $\Pi$ be a set of monitor-to-monitor paths with no internal monitors that covers every link of a connected network $G$. Suppose an eligible first-step probe on a path in $\Pi$ satisfies the conditions of Theorem~\ref{thm:decoherence_identifiability}. Under the same common intermediate-node memory rate $\Gamma$ throughout the network, $\mathcal{P}_{\Pi}^{\star}$ globally identifies the network's link depolarization parameters, swapping \ac{BSM} depolarization parameters at intermediate nodes, per-attempt link generation success probabilities, and $\Gamma$.
\end{theorem}

\begin{proof}
    It follows from Theorems~\ref{thm:decoherence_identifiability} and~\ref{thm:loss_identifiability} that, for a given path $P$, the probes in $\mathcal{P}^{\star}_P$ uniquely identify per-attempt link generation success probabilities and Werner parameters for all links in $P$, and the common decoherence rate $\Gamma$ and \ac{BSM} depolarizing parameters for all intermediate nodes in $P$. The first-step probes determine $\Gamma$ for all paths. For a one-link path, Theorem~\ref{thm:path_identifiability} and the direct linear probe identify its link parameters. By definition, every link in $E$ is contained in at least one path in $\Pi$, and every path in $\Pi$ begins and ends in a monitor. These imply that every intermediate node in $V_I$ is an intermediate node in at least one path in $\Pi$. Hence, it also follows from the path results that the stated network parameters are globally identifiable from the probe set $\mathcal{P}_{\Pi}^{\star}$.
\end{proof}

When every node is a monitor, direct linear probes on all links identify the link parameters by Theorem~\ref{thm:path_identifiability}, and the model has no intermediate-node parameters.

The same argument used in Theorem~\ref{thm:qnt_identifiability} applies when the intermediate-node rate is constant on each path, although it differs between different paths. In that case, each distinct path-wise rate requires its own first-step data. Paths that share an intermediate node must agree on that node's rate. Paths in $\Pi$ can share both nodes and links. When links and intermediate nodes are part of multiple paths in $\Pi$, their parameters are encoded in the probe states of all paths they belong to. The corresponding probes then provide multiple observations of the shared parameters, which can improve estimation precision.

\section{Parameter Estimation and Estimation Precision}\label{sec:estimation}

Having established parameter identifiability, we develop estimators for the link and \ac{BSM} depolarizing parameters, the common intermediate-node memory decoherence rate, and the link generation success probabilities. We then derive the \acp{FIM} for the observed probe statistics.

In the first step, let $N_\star^{\mathrm{att}}$ denote the number of attempts to realize $p_\star$, and let $N_{p_1}$ and $N_{p_2}$ denote the counts in its two completion classes. Let $a_\star$ denote the probability that an execution of $p_\star$ reaches the completion stage, and $q_\star$ denote the success probability per attempt on the last link of its route. The total generation probabilities of the two classes $p_1$ and $p_2$ of $p_\star$ are $\pi_1=a_\star q_\star$ and $\pi_2=a_\star(1-q_\star)q_\star$, respectively. If the last link is loss-free, deliberately discarding the first successful pair in the completion stage with probability $r\in(0,1)$ gives class probabilities $a_\star(1-r)$ and $a_\star r$, respectively. The two class counts and the failure count follow a multinomial distribution with probabilities $\pi_1,\pi_2$, and $1-\pi_1-\pi_2$, respectively.

For each probe $p\in\mathcal P_P$ in the second step, let $N_p^{\mathrm{att}}$ denote the number of probing attempts and $N_p$ the number of heralded successes. Under the independent generation model,
\begin{equation}
N_p\sim\operatorname{Binomial}\!\left(N_p^{\mathrm{att}},s_p\right),
\label{eq:success_count_distribution}
\end{equation}
where $s_p$ follows~\eqref{eq:probe_success}. The timing and measurement outcomes are recorded for each successful realization. The path-level formulas below use a path with an eligible first-step probe. When first-step data are shared across paths, their contributions enter the network likelihood and \ac{FIM} once. The link parameters of a single-link path use only its second-step data.

\subsection{Maximum Likelihood Estimation}
\label{subsec:mle}

Let $\mathcal H$ denote the recorded heralding and timing data, $\mathcal X_1$ the first-step measurement data, and $\mathcal X_2$ the subsequent, post-processed measurement data. The likelihood factors as
\begin{equation}
\begin{aligned}
\mathcal L(\boldsymbol{\beta}_P,\boldsymbol{\eta}_P)
&=\mathcal L_{\mathrm{herald}}(\boldsymbol{\eta}_P;\mathcal H)\\
&\quad{}\times\mathcal L_{\mathrm{meas}}
  (\boldsymbol{\beta}_P;\mathcal X_1,\mathcal X_2\mid\mathcal H),
\end{aligned}
\label{eq:joint_likelihood_factorization}
\end{equation}
where the heralding distribution is governed by the generation success probabilities. The measurement likelihood conditions the first-step outcomes on their completion classes and the second-step outcomes on their timing records and the randomization programmed using $\mathcal X_1$.

\subsubsection{Estimation of Link, BSM, and Memory Decoherence Parameters}

Let $P_p(x;\xi)$ be the probability of readout outcome $x$ for probe $p$ with effective observed parameter $\xi$. Under independent realizations, the conditional measurement likelihood is
\begin{equation}
\begin{aligned}
\mathcal L_{\mathrm{meas}}(\boldsymbol{\beta}_P)
&= \prod_{j=1}^{2}\prod_{i=1}^{N_{p_j}}
   P_{p_\star}(x_{p_j,i};\xi_{p_j})\\
&\quad{}\times
   \prod_{p\in\mathcal P_P}\prod_{i=1}^{N_p}
   P_p(x_{p,i};\xi_{p,i}).
\end{aligned}
\label{eq:measurement_likelihood}
\end{equation}
Here $\xi_{p_j}$ is the effective observed parameter for first-step class $p_j$, and $\xi_{p,i}$ follows~\eqref{eq:effectiveObservedParameter}. When fitting $\boldsymbol{\beta}_P$, the recorded timing and programmed randomization coefficient of every realization are fixed.

For a group of $N>0$ cyclic probe readouts with a common effective observed parameter, let $N_{00}$ denote the number of $\Phi^{+}$ outcomes. Its unconstrained estimate is
\begin{equation}
\widetilde{\xi}=\frac{4N_{00}-N}{3N}.
\label{eq:mle_cyclic_theta}
\end{equation}
For $N>0$ linear probe readouts with a common effective observed parameter, let $N_{\mathrm{same}}=N_{00}+N_{11}$. The corresponding estimate is
\begin{equation}
\widetilde{\xi}=\frac{2N_{\mathrm{same}}-N}{N}.
\label{eq:mle_linear_theta}
\end{equation}
These count formulas estimate the effective observed parameters for cyclic and linear probes. Division by the known $\kappa_p$ removes the effect of monitor readout errors. The timing model accounts for memory decoherence and any applied randomization.

The first estimation step applies~\eqref{eq:mle_cyclic_theta} for a cyclic probe or~\eqref{eq:mle_linear_theta} for a linear probe to each of the two first-step classes to estimate the corresponding effective probe parameters $\tilde{\xi}_{p_1}$ and $\tilde{\xi}_{p_2}$. From the effective probe parameter ratio shown in~\eqref{eq:recover_gamma}, the known memory decoherence rate of the initiating monitor allows computing the estimate $\hat{\Gamma}$ for the intermediate node rate $\Gamma$, subject to the nonnegative rate constraint, as shown in~\eqref{eq:mle_gamma}. A constrained two-class likelihood fit can handle estimates outside the physical range when both classes have been observed. Appendix~\ref{app:mle} presents a detailed derivation of the estimator.

In the second estimation step, fixing the rate at $\widehat{\Gamma}$ gives a common modeled effective observed parameter for the post-processed realizations of each probe. After removing the known factors and the estimated intermediate node decoherence effect, the resulting effective probe parameter estimates can be used to estimate the link and \ac{BSM} parameters, as detailed in Appendix~\ref{app:mle}. These are two-step plug-in estimators relying on the identifiability equations used in the proof of Theorem~\ref{thm:path_identifiability}. For joint estimation with the rate treated as unknown, one can maximize~\eqref{eq:measurement_likelihood} over the physical parameter domain. This likelihood retains the physical exposure of each realization and accommodates a finite-sample estimate of $\Gamma$ and shared parameters across paths.

\subsubsection{Estimation of Link Loss Parameters}

We estimate link generation success probabilities from the second-step heralded success statistics. Each probe setting has the binomial \ac{MLE}
\begin{equation}
\widehat{s}_p=\frac{N_p}{N_p^{\mathrm{att}}},
\label{eq:mle_probe_success}
\end{equation}
for $N_p^{\mathrm{att}}>0$. The first-step window and deliberate discard rule have their own class probabilities. The first-step counts are kept separate from these second-step binomial counts.

The direct linear probe gives $\widehat{\eta}_1=\widehat{s}_{L_{\mathrm{dir}}}$ for $L=1$. For $L\geq2$, substituting the $L$ distinct cyclic success probability estimates into the recovery relations of Theorem~\ref{thm:loss_identifiability} gives closed-form joint \acp{MLE} of the window-level success probabilities, provided the estimates are well defined and admissible. Using all second-step probes gives the log-likelihood, up to an additive constant,
\begin{equation}
\begin{aligned}
\ell_{\mathrm{loss}}(\boldsymbol{\eta}_P)
&=\sum_{p\in\mathcal P_P}\Big[
N_p\log s_p \\
&\quad{}+(N_p^{\mathrm{att}}-N_p)\log(1-s_p)\Big].
\end{aligned}
\label{eq:loss_log_likelihood}
\end{equation}
The joint \ac{MLE} is
\begin{equation}
\widehat{\boldsymbol{\eta}}_P
=
\underset{\boldsymbol{\eta}_P\in(0,1]^L}
{\arg\max}\;
\ell_{\mathrm{loss}}(\boldsymbol{\eta}_P),
\label{eq:joint_mle_eta}
\end{equation}
when the maximum is attained in the admissible domain, using the binomial likelihood limit at $\eta_k=1$. Applying~\eqref{eq:individual_success} and  invariance of the \ac{MLE}, the per-attempt success probability estimate is
\begin{equation}
\widehat{q}_k=1-(1-\widehat{\eta}_k)^{1/M_k}.
\label{eq:mle_individual_success}
\end{equation}

\subsection{Fisher Information Matrix}
\label{subsec:fim}

\subsubsection{FIM and QFIM of Individual Probes}

For the parameter vector $\boldsymbol{\beta}_P$ in~\eqref{betap}, the Fisher information of a successful realization $i$ of probe $p$ is
\begin{equation}
F_{\mu\nu}^{(p,i)}
=
\sum_x \frac{1}{P_p(x;\xi_{p,i})}
\frac{\partial P_p(x;\xi_{p,i})}{\partial\beta_P^\mu}
\frac{\partial P_p(x;\xi_{p,i})}{\partial\beta_P^\nu}.
\label{eq:fim_definition}
\end{equation}
In these derivatives, $\kappa_p$, the physical exposure $\tau_{p,i}$, and the programmed randomization coefficient $c_i$ are fixed. The same formulation applies to completed first-step measurements, with $c_i=1$ and physical exposure $T_{p_j}$ in class $p_j$.

For a cyclic probe, the initiating monitor performs a Bell readout. Its outcome probabilities are
\begin{equation}
\label{eig}
\begin{aligned}
P_{C_r}(\Phi^+;\xi)&=\frac{1+3\xi}{4},\\
P_{C_r}(\Phi^-;\xi)=P_{C_r}(\Psi^+;\xi)
=P_{C_r}(\Psi^-;\xi)&=\frac{1-\xi}{4}.
\end{aligned}
\end{equation}
For a linear probe, local $Z$-basis readouts at the two monitors give
\begin{equation}
\begin{aligned}
P_{L_r}(00;\xi)=P_{L_r}(11;\xi)&=\frac{1+\xi}{4},\\
P_{L_r}(01;\xi)=P_{L_r}(10;\xi)&=\frac{1-\xi}{4}.
\end{aligned}
\end{equation}
For cyclic and linear probes, the scalar Fisher information with respect to the effective observed parameter are
\begin{align}
K_{C_r}(\xi)
&=\frac{3}{(1+3\xi)(1-\xi)},\text{ and}
\label{eq:cyclic_fim_compact}\\
K_{L_r}(\xi)
&=\frac{1}{1-\xi^2},
\label{eq:linear_fim_compact}
\end{align}
respectively.
A Bell-basis measurement attains the \ac{QFIM} of the Werner state whose Bell spectrum is given by~\eqref{eig}. For the recorded cyclic-probe outcomes this spectrum has parameter $\xi_{p,i}$, whereas the physical pre-readout state has parameter $\theta_{p,i}$. The precision analysis uses the classical \acp{FIM} of the corresponding readout statistics. See Appendix~\ref{app:fim} for the derivations.

Using the parameter multiplicities defined for~\eqref{eq:effecParam}, we define the sensitivity vector
\begin{equation}
\begin{aligned}
\mathbf u_{p,i}=\bigg(
&\frac{a_{p,1}}{w_1},\ldots,\frac{a_{p,L}}{w_L},
\frac{c_{p,1}}{b_1},\ldots,\frac{c_{p,L-1}}{b_{L-1}},\\
&-\tau_{p,i}\frac{\partial\Gamma_p}{\partial\Gamma}
\bigg)^{\mathsf T}
\end{aligned}
\label{eq:probe_sensitivity_vector}
\end{equation}
for the $i$-th realization of probe $p$, where the multiplicities of parameters absent from the probe are zero. For storage between an initiating monitor and an intermediate node, $\partial\Gamma_p/\partial\Gamma=1$. Note that linear probes over a single link do not have dependency on $\Gamma$. The \ac{FIM} of the $i$-th realization of probe $p$  is
\begin{equation}
\mathbf F^{(p,i)}
= K_p(\xi_{p,i})\,\xi_{p,i}^{\,2}
  \mathbf u_{p,i}\mathbf u_{p,i}^{\mathsf T}.
\label{eq:probe_fim_outer_product}
\end{equation}
Thus readout errors and randomization affect the effective observed parameter and the Fisher information, and the sensitivity to $\Gamma$ is governed by physical storage. For a prescribed-exposure experiment without programmed randomization, the exposure in~\eqref{eq:probe_sensitivity_vector} is the prescribed storage time.

\subsubsection{Joint FIM under Heralded Loss}

Conditioned on the recorded heralds, times, and the first-step data, the second-step measurement information is given by
\begin{equation}
\mathbf F_2(\boldsymbol{\beta}_P\mid\mathcal H,\mathcal X_1)
=\sum_{p\in\mathcal P_P}\sum_{i=1}^{N_p}\mathbf F^{(p,i)}.
\label{eq:conditional_total_fim}
\end{equation}
Each step's conditional score, \textit{i.e.,} the gradient of its conditional log-likelihood with respect to the unknown parameters, has zero mean given the data preceding it. Averaging the first-step information over its class counts and the second-step information over the recorded data gives
\begin{equation}
\begin{aligned}
\overline{\mathbf F}_{\boldsymbol{\beta}_P}
&=N_\star^{\mathrm{att}}\sum_{j=1}^{2}\pi_j\mathbf F^{(p_j)}\\
&\quad{}+\mathbb E_{\mathcal H,\mathcal X_1}
\bigl[\mathbf F_2(\boldsymbol{\beta}_P\mid\mathcal H,\mathcal X_1)\bigr].
\end{aligned}
\label{eq:expectedFIM}
\end{equation}
Here $\mathbf F^{(p_j)}$ is the Fisher information in one first-step measurement in class $p_j$.
The \ac{FIM} in~\eqref{eq:expectedFIM} is nonsingular when the sensitivity vectors with positive Fisher weights span the parameter space. For a path, the difference between the two first-step sensitivities isolates the rate parameter, and the second-step probes span the remaining parameters by the identifiability result from Theorem~\ref{thm:path_identifiability}. This requires positive sampling probabilities for both first-step classes and the second-step probes.

By~\eqref{eq:joint_likelihood_factorization}, the measurement and heralding scores are orthogonal, so their joint \ac{FIM} is block diagonal,
\begin{equation}
\mathbf F_{\mathrm{joint}}
=
\begin{pmatrix}
\overline{\mathbf F}_{\boldsymbol{\beta}_P}&\mathbf 0\\
\mathbf 0&\mathbf F_{\boldsymbol{\eta}_P}
\end{pmatrix}.
\label{eq:joint_block_fim}
\end{equation}
The count-based FIM uses the second-step success and failure counts. At interior values of $\boldsymbol{\eta}_P$, $\partial s_p/\partial\eta_k=r_{p,k}s_p/\eta_k$, so their contribution to the loss block is
\begin{equation}
F_{\eta_k\eta_l}
=
\sum_{p\in\mathcal P_P}N_p^{\mathrm{att}}
\frac{r_{p,k}r_{p,l}s_p}
{\eta_k\eta_l(1-s_p)}.
\label{eq:fim_eta}
\end{equation}
Additional information about loss in the detailed generation records can be included through their heralding likelihood. Heralded loss affects the measurement information by changing the expected numbers of successful realizations.

For nonsingular information blocks and under the usual regularity conditions, the bounds for unbiased estimators are
\begin{align}
\operatorname{CRB}(\beta_P^\mu)
&=\left[\overline{\mathbf F}_{\boldsymbol{\beta}_P}^{-1}\right]_{\mu\mu},
\label{eq:crb_beta}\\
\operatorname{CRB}(\eta_k)
&=\left[\mathbf F_{\boldsymbol{\eta}_P}^{-1}\right]_{kk}.
\label{eq:crb_eta}
\end{align}
In the numerical benchmark, the two exposure times used to estimate the rate are scheduled independently and readout is ideal. The memory parameter in its FIM denotes a common effective pair rate. In the loss-free benchmark the generation success probabilities are known and only the measurement information is used.

\section{Numerical Analysis}\label{numerical analysis}

We first consider a four-link measurement path to investigate the effects of link depolarization, imperfect entanglement-swapping \acp{BSM}, memory decoherence, and heralded link loss on estimation precision. We then evaluate monitor placement, path selection, and probe resource requirements on the SURFnet Core topology~\cite{pouryousef2024resource,pouryousef2024surfnet}.
Throughout the numerical analysis, we use ideal monitor readout, such that $b_m = d_m = 1$ for each monitor $v_m \in V_M$ and a common effective pair decoherence rate $\Gamma_{\mathrm{pair}}$, denoted by $\Gamma$ in the figures. 

Under the benchmark's common pair rate and ideal readout assumptions, a setting at the physical storage time $T_{p_j}$ in~\eqref{eq:effectiveDecoherenceTime1} reproduces the readout distribution conditional on success in first-step class $p_j$. In the two-step protocol, both classes arise from attempts of the same probe, and their frequencies are determined by the heralded completion slots. In the second step, when $\widehat{\Gamma}_p=\Gamma_p$, outcome randomization yields the same readout distribution as a benchmark setting at the target exposure $T_p=S_p+W_f$ in~\eqref{eq:effectiveDecoherenceTime2}.

Moreover, let $t_0$ be an arbitrary reference time. The numerical benchmark operates with the dimensionless storage times $T_p/t_0$ and pair decoherence rates $\Gamma_{\mathrm{pair}}t_0$. Their product determines the decoherence factor $e^{-\Gamma_{\mathrm{pair}}T_p}$. A physical value for $t_0$ is only necessary if one wants to convert the reported times and rates to physical units.

\subsection{Estimation Precision and Finite-Sample Performance}
\label{subsec:estimation_validation}

\begin{figure*}[t!]
\centering
\subfloat[\label{combined}]{%
\includegraphics[width=0.30\textwidth]{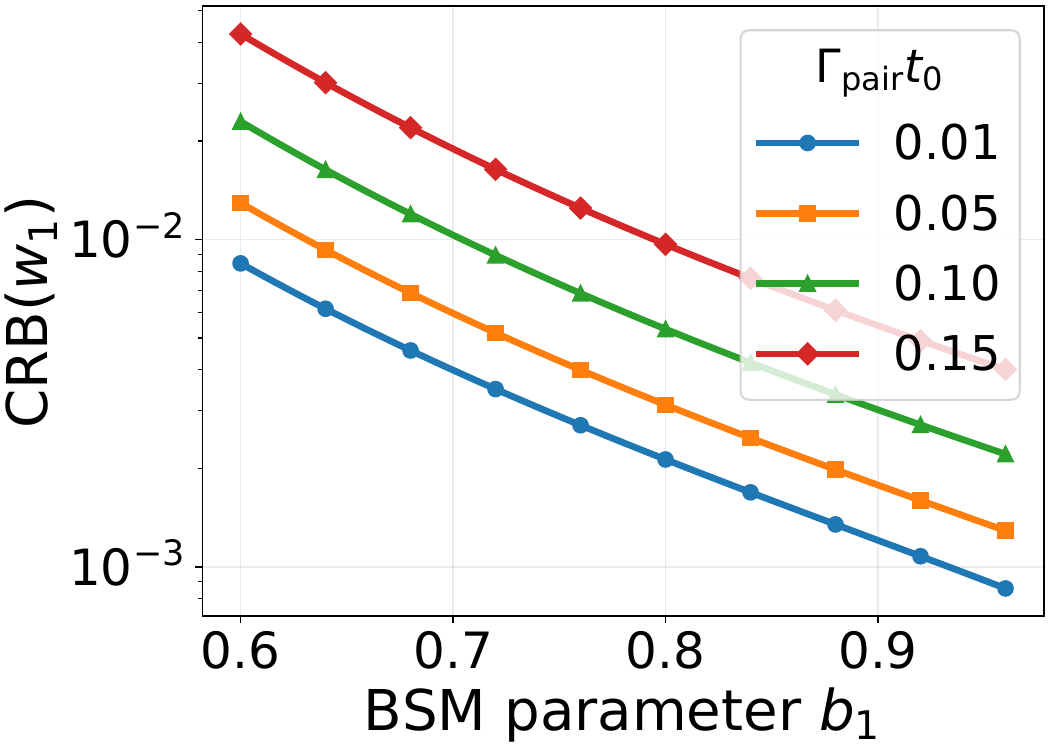}}%
\hfill
\subfloat[\label{time}]{%
\includegraphics[width=0.30\textwidth]{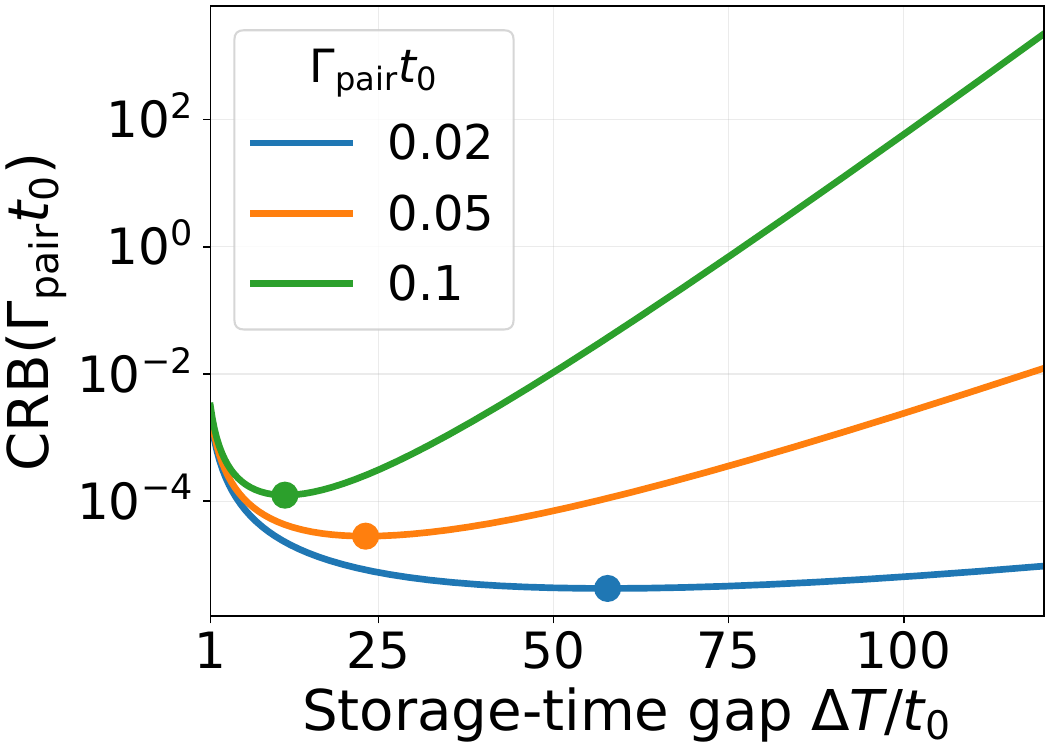}}%
\hfill
\subfloat[\label{loss}]{%
\includegraphics[width=0.30\textwidth]{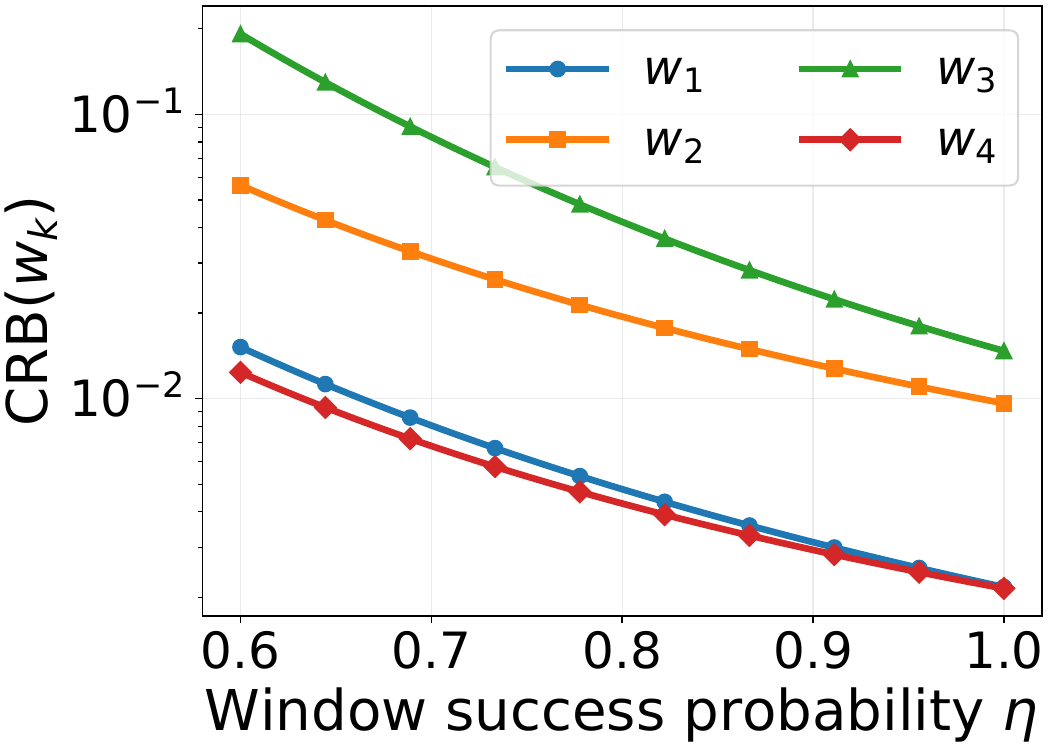}}%
\caption{Prescribed-exposure benchmark for a four-link path with ideal monitor readout. Panel (a) shows the \ac{CRB} of $w_1$ versus the swapping depolarizing parameter $b_1$ for different pair decoherence rates. Panel (b) shows the \ac{CRB} of $\Gamma_{\mathrm{pair}}t_0$ using the two $C_1$ calibration settings, with $T_1=t_0$ and $T_2=t_0+\Delta T$. The sweep starts at the protocol gap $\Delta T=t_0$, where $T_2=2t_0$. The markers indicate the minima. Panel (c) shows the link-parameter \acp{CRB} as the common window success probability $\eta$ varies with the window cap fixed. Unless varied, $w_k=0.9$, $(b_1,b_2,b_3)=(0.8,0.9,0.95)$, $\Gamma_{\mathrm{pair}}t_0=0.05$, and $\eta_k=0.9$ with $M_k=2$ and $q_k=1-\sqrt{0.1}$. Panels (a) and (c) use calibration exposures $t_0$ and $2t_0$. The second-step targets are $2t_0$ for $C_1$ and $C_4$, $6t_0$ for $C_2$ and all three linear probes, and $10t_0$ for $C_3$. Each setting receives $1000$ probe attempts.}
\label{nonidea}
\end{figure*}

\begin{figure*}[t!]
\centering
\subfloat[\label{mle1}]{%
\includegraphics[width=0.30\textwidth]{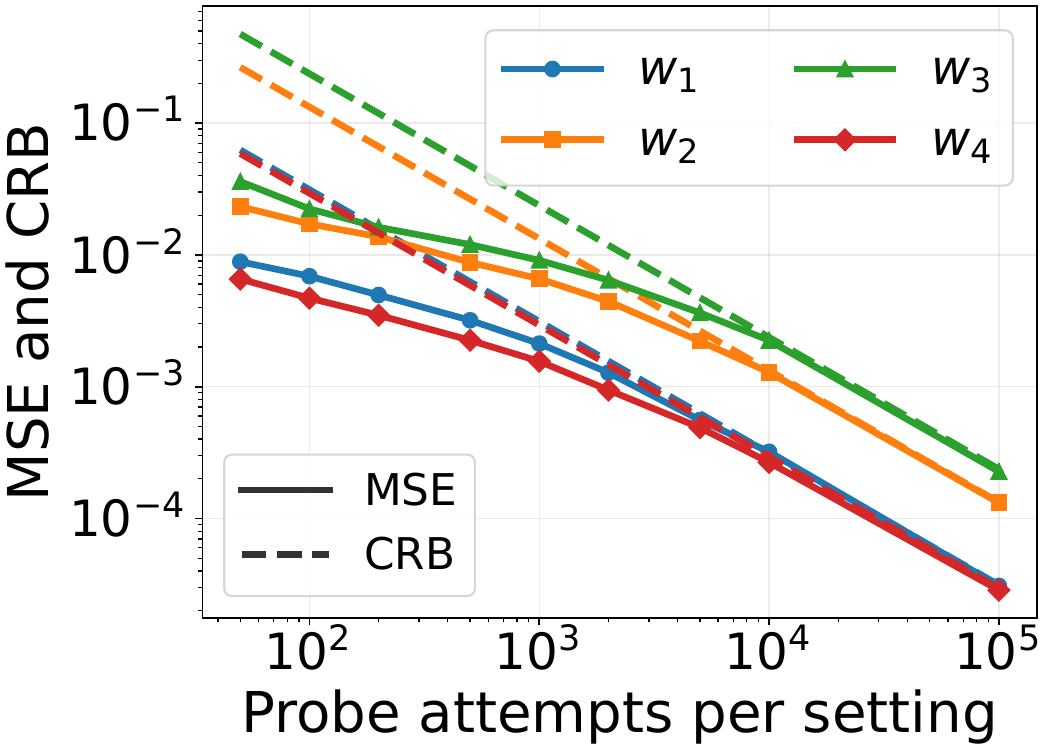}}%
\hfill
\subfloat[\label{mle2}]{%
\includegraphics[width=0.30\textwidth]{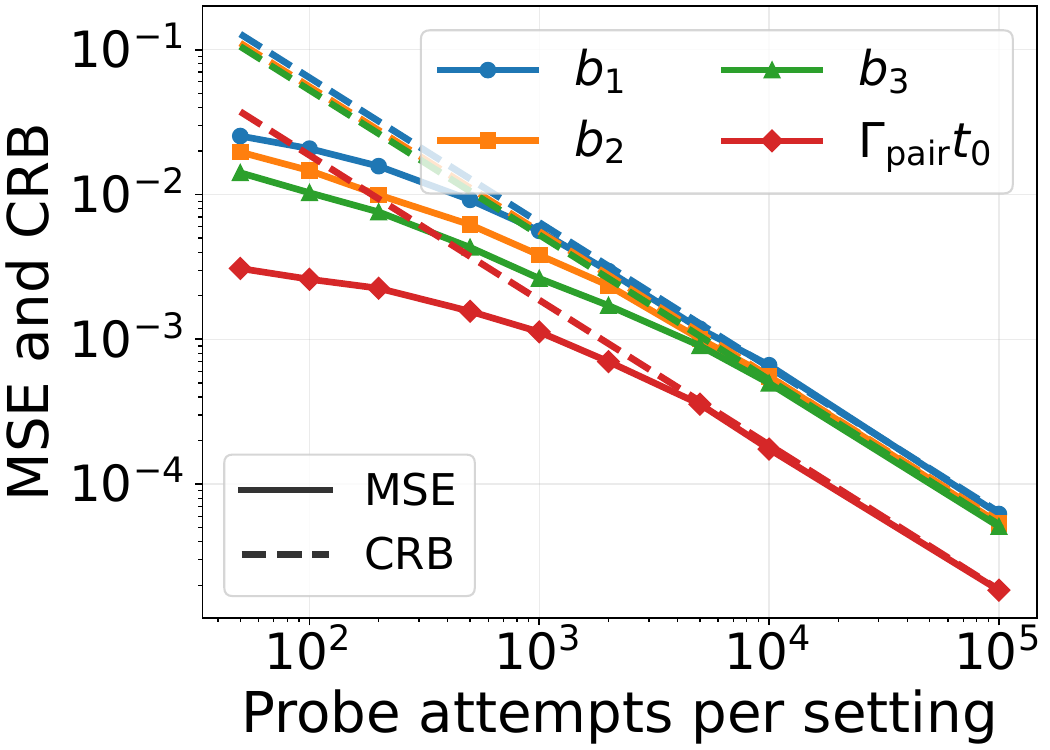}}%
\hfill
\subfloat[\label{mle3}]{%
\includegraphics[width=0.30\textwidth]{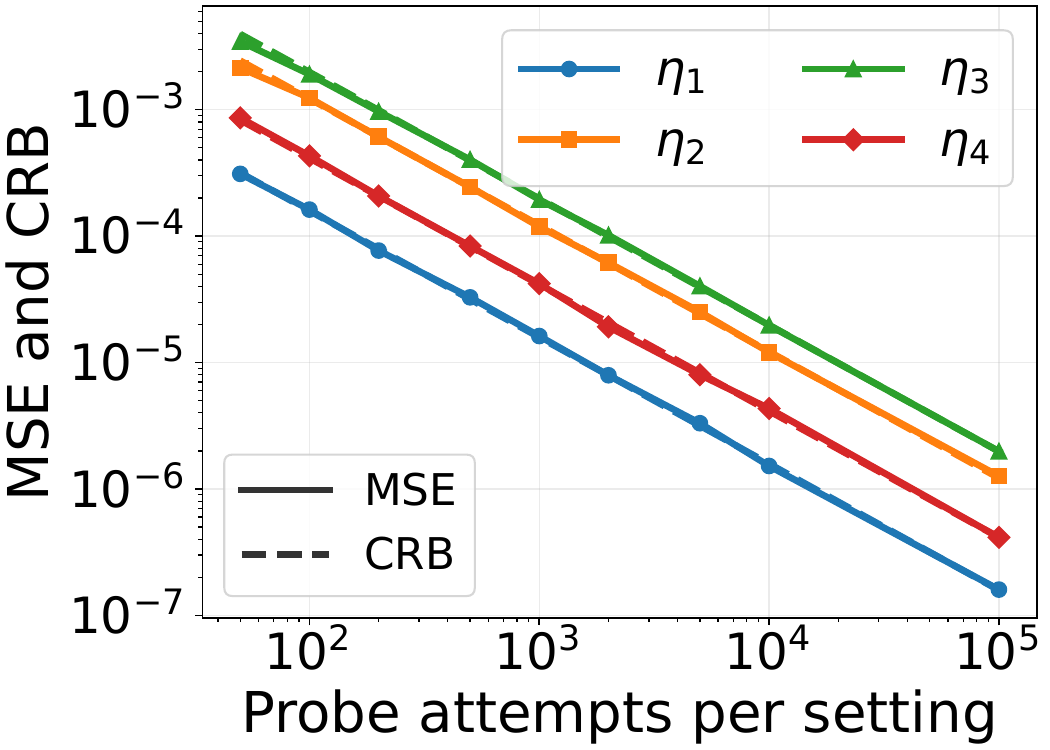}}%
\caption{Monte Carlo evaluation of the four-link prescribed-exposure benchmark. Panels (a) and (b) show joint estimation of the link parameters $w_1,\ldots,w_4$, the swapping parameters $b_1,b_2,b_3$, and the dimensionless rate $\Gamma_{\mathrm{pair}}t_0$. Panel (c) shows joint estimation of the window success probabilities $\eta_1,\ldots,\eta_4$ from heralded success and failure counts. The true values are $w_k=0.9$, $(b_1,b_2,b_3)=(0.8,0.9,0.95)$, $\Gamma_{\mathrm{pair}}t_0=0.05$, and $\eta_k=0.9$ with $M_k=2$ and $q_k=1-\sqrt{0.1}$. The two calibration exposures and the seven second-step targets are those of Fig.~\ref{nonidea}(a). For each value of $N$, the benchmark uses $2000$ trials with $N$ probe attempts per setting. Solid curves show empirical \acp{MSE} and dashed curves show the corresponding \acp{CRB}.}
\label{mle_validation}
\end{figure*}

We construct the benchmark \ac{FIM} for $w_1,\ldots,w_4$, $b_1,b_2,b_3$, and $\Gamma_{\mathrm{pair}}$ from the four cyclic and three linear probe configurations in Fig.~\ref{figprobes}, with $C_1$ realized at both prescribed exposures.

For the four-link benchmark, we take $t_0$ to be the duration of one entanglement-generation attempt on any link. Each second-step window allows $M_k = 2$ attempts and lasts $2t_0$. We use the same per-attempt success probability $q_k=q$ on all four links, with
\begin{equation}
    q = 1 - \sqrt{0.1} \approx 0.684
\end{equation}
as a baseline. Therefore, from~\eqref{eq:link_success}, the stage success probability is $\eta_k = \eta =1-(1-q)^2=0.9$ for every generation stage. The calibration exposures $t_0$ and $2t_0$ are the two completion times of $C_1$ in~\eqref{eq:effectiveDecoherenceTime1}. For each second-step probe, we obtain its target by summing the intermediate and final windows along its route, as in~\eqref{eq:effectiveDecoherenceTime2}. The benchmark allocates attempts independently to the two calibration settings and the seven second-step settings, using the probe success law in~\eqref{eq:probe_success} for each setting.

We first analyze the combined influence of imperfect entanglement swapping and memory decoherence on link parameter estimation. Fig.~\ref{combined} shows the \ac{CRB} of $w_1$ as a function of $b_1$ for different pair decoherence rates. Increasing $b_1$ reduces the \ac{CRB}, and higher decoherence raises it at each value of $b_1$. The reported bounds use the inverse of the complete benchmark \ac{FIM}, which accounts for joint estimation of the link, swapping, and decoherence parameters.

We next investigate how the separation between the exposure times of the two probe classes used to estimate $\Gamma_{\mathrm{pair}}$ affects estimation. To this purpose, we fix $T_1=t_0$ for the first class of probe $C_1$ and vary the completion time for the second class as $T_2 = T_1+\Delta T$. This study evaluates what happens if the two classes of probe $C_1$ could have arbitrary different times, not being restricted by the $T_2 = 2 T_1$ relation explored in the two-step probing method.
Fig.~\ref{time} shows the resulting \ac{CRB} for different pair decoherence rates. At small $\Delta T$, the two exposures yield similar effective observed parameters. Increasing $\Delta T$ initially makes the decay easier to distinguish. At large $\Delta T$, the effective observed parameter of the second probe approaches zero. An intermediate separation therefore minimizes the \ac{CRB} in this benchmark, and the minimizing separation decreases as $\Gamma_{\mathrm{pair}}$ increases. The difference between the two-step protocol operating point and the minima of each curve indicates that more efficient estimation of $\Gamma_{\mathrm{pair}}$ can be achieved if decoherence exposure in the completion stage is controlled with finer granularity. We leave this direction for future work.

We examine the impact of heralded link loss by varying the common window-level success probability $\eta$ from $0.6$ to $1$ in Fig.~\ref{loss}. The \acp{CRB} of all four link parameters decrease as successful probe observations become more frequent. Their different values reflect the distinct participation of the links in cyclic and linear probes. In this benchmark, the contribution of each setting is weighted by its expected number of successful probe measurements.

We evaluate the finite-sample performance of the constrained joint \ac{MLE} at different attempt budgets in Figs.~\ref{mle1} and~\ref{mle2}. Each setting uses binomially sampled herald counts with window-level link success probabilities $\eta = 0.9$. The empirical \acp{MSE} decrease as the number of attempts increases and approach the corresponding \acp{CRB} at large budgets. At small budgets, some empirical \acp{MSE}, particularly for the intermediate-node \ac{BSM} parameters, fall below the corresponding unbiased-estimator bound. Finite-sample bias from the constrained fit can account for this behavior.

We next estimate the window-level link success probabilities $\eta_k$ from heralded success and failure counts. Fig.~\ref{mle3} compares the empirical \acp{MSE} with the \acp{CRB} based on all scheduled cyclic and linear settings in the benchmark. The \acp{MSE} approach the \acp{CRB} with increasing budgets. Although the four links have the same $\eta_k$, each link is used by different cyclic probes and each successful cyclic probe requires two pairs per participating link. Every linear probe requires one pair per traversed link. These multiplicities yield unequal Fisher information contributions across links.

\subsection{SURFnet Core Network Evaluation}
We now consider the SURFnet Core network, a real-world backbone network topology representing the interconnected communication nodes and links of the Dutch research and education network. The network consists of 54 nodes and 64 links.

\begin{algorithm}[!t]
\caption{Minimum Monitor Count for Complete Network Link Coverage}
\label{alg:min_monitor}
\begin{algorithmic}[1]
\Require Connected undirected graph $G=(V,E)$, $|V|\geq 2$
\Ensure Minimum number of monitors $m_{\min}$

\State $\mathcal{L}\gets\{v\in V:\deg(v)=1\}$
\State $(\mathcal{A},\mathcal{B})
\gets\Call{DFSBlockDecomposition}{G}$
\State $\mathcal{B}_{\mathrm{leaf}}\gets
\{B\in\mathcal{B}:|B\cap\mathcal{A}|=1\}$

\State $r\gets 0$
\ForAll{$B\in\mathcal{B}_{\mathrm{leaf}}$}
    \State $R_B\gets B\setminus\mathcal{A}$
    \If{$R_B\cap\mathcal{L}=\emptyset$}
        \State $r\gets r+1$
    \EndIf
\EndFor

\State $m_{\min}\gets\max\{2,|\mathcal{L}|+r\}$
\State \Return $m_{\min}$
\end{algorithmic}
\end{algorithm}

\begin{algorithm}[!t]
\caption{Highest-Degree Monitor Placement and Probe Resource-Aware Measurement Path Selection}
\label{alg:degree_placement}
\begin{algorithmic}[1]
\Require Connected graph $G=(V,E)$, number of monitors $m\geq m_{\min}$, leaf nodes $\mathcal{L}$, leaf-block regions $\{R_B\}$
\Ensure Monitor set $M^*$ and selected measurement paths $\mathcal{P}^*$

\State $\mathcal{S}\gets\emptyset$

\ForAll{$M\subseteq V$, $|M|=m$}
    \If{$\mathcal{L}\nsubseteq M$ or
    $\exists R_B:M\cap R_B=\emptyset$}
        \State \textbf{continue}
    \EndIf
    \State $D(M)\gets\sum_{v\in M}\deg_G(v)$
    \State $\mathcal{S}\gets
    \mathcal{S}\cup\{(M,D(M))\}$
\EndFor

\State $D^*\gets\max_{(M,D)\in\mathcal{S}}D$
\State $\mathcal{S}^*\gets
\{M:(M,D)\in\mathcal{S},\,D=D^*\}$
\State $M^*\gets\Call{LexicographicFirst}{\mathcal{S}^*}$

\State $\mathcal{P}\gets
\Call{AllValidPaths}{G,M^*}$

\ForAll{$p\in\mathcal{P}$}
    \State $L_p\gets |E(p)|$
    \State $c_p\gets 2L_p(L_p-1)
    +L_p+1$
    \State Define $x_p\in\{0,1\}$
\EndFor

\State Solve the following ILP:
\Statex \hspace{\algorithmicindent}
$\displaystyle\min_{\{x_p\}}
\sum_{p\in\mathcal{P}}c_p x_p$
\Statex \hspace{\algorithmicindent}
$\text{subject to}$
\Statex \hspace{\algorithmicindent}
$\displaystyle\sum_{p:e\in E(p)}x_p\geq1,
\quad\forall e\in E$

\State $\mathcal{P}^*\gets
\{p\in\mathcal{P}:x_p=1\}$

\ForAll{$p\in\mathcal{P}^*$}
    \State Assign $L_p$ cyclic and $L_p-1$ linear \ac{QNT} probes
\EndFor

\State \Return $M^*,\mathcal{P}^*$
\end{algorithmic}
\end{algorithm}

For the SURFnet precision benchmark, we set $w_k=0.94$ and $b_j=0.97$ at intermediate nodes. All links take time $t_0$ per generation attempt. We set $q_k = 1$ for all links, such that $\eta_k = 1$, in order to isolate the effects of link depolarization, imperfect swapping, and memory decoherence from link loss. Since $q_k = 1$, generation attempts always succeed and we define $W_k = t_0$ such that $M_k=1$ for all second-step generation windows. Thus, a second-step probe with $n_p$ link traversals has storage time $(n_p-1)t_0$, since each traversal after initialization takes one slot. In addition, for completion stages in Step~2, the first generation attempt always succeeds, so the storage time equals the target exposure in~\eqref{eq:effectiveDecoherenceTime2}. The calibrated monitor memory rates and the true common intermediate-node rate are each $0.003\,t_0^{-1}$. Thus, $\Gamma_{\mathrm{pair}}=0.006\,t_0^{-1}$ for any pair of nodes.

For each placement, we use probe $C_1$ on the first selected path with an intermediate node for calibration. Given that link-level entanglement generation always succeeds, we rely on the deliberate discard mechanism for the first estimation step. In particular, we deliberately discard the first-attempt pair with probability $1/2$, so the two completion classes at $t_0$ and $2t_0$ each occur with probability $1/2$. We divide the total budget of $10^6$ probe attempts equally across all probes within $\mathcal{P}_\Pi^{\star}$ to obtain \acp{CRB}. The expected calibration information in~\eqref{eq:expectedFIM} therefore weights the \ac{FIM} of each completion class by half of the calibration allocation. Increasing the number of monitors can reduce the number of unknown swapping parameters, potentially improving precision, while also changing the number of attempts allocated to each probe.

Algorithm~\ref{alg:min_monitor} determines the minimum number of monitors required for complete network link coverage through structural analysis of the network. It first identifies leaf nodes and uses \ac{DFS} to determine articulation points, i.e.,
nodes whose removal disconnects the network, and biconnected components, i.e., maximal subgraphs that remain connected after the removal of any single node. The latter are used to identify leaf-block regions, which must contain at least one monitor outside their articulation points. The minimum monitor count is then obtained by accounting for all leaf nodes and any additional leaf-block regions requiring monitor placement. For the SURFnet Core topology, no leaf nodes or leaf-block regions are identified, yielding $m_{\min}=2$.

Algorithm~\ref{alg:degree_placement} determines the monitor locations and associated measurement paths for a specified number of monitors $m\geq m_{\min}$. Among all feasible monitor sets as defined in Proposition~\ref{prop:degree_placement}, the placement maximizing the sum of node degrees is selected. When placements tie, we sort the node names within each tied set and select them in ascending lexicographic order. Lexicographic tie breaking implies that all monitors selected in a $k$  monitor placement are present in a $k + 1$ monitor placement. For the selected monitor configuration, all simple paths connecting distinct monitor nodes without intermediate monitors are enumerated as candidate measurement paths. An \ac{ILP} subsequently selects a subset of these paths that provides complete network link coverage while minimizing the total probe-resource cost. The \ac{ILP} optimizes path selection for the fixed highest-degree placement. The solution is therefore resource-optimal for that placement, and global optimality over all monitor locations requires a joint optimization of placement and path selection, which we leave for future work.

The enumeration over all $\binom{|V|}{m}$ monitor sets in Algorithm~\ref{alg:degree_placement} can be replaced by a greedy rule that attains the same degree sum. The rule selects all leaf nodes, adds the highest-degree vertex of each leaf-block region $R_B$ free of leaf nodes, and fills the remaining positions with the highest-degree vertices among the rest. An exchange argument proves optimality. Every feasible set contains the leaf nodes and at least one vertex of each such region, and replacing that vertex by the highest-degree vertex of its region keeps the set feasible with an equal or larger degree sum. SURFnet Core has no leaf or leaf-block constraints. Sorting its nodes by decreasing degree and then by name therefore gives nested monitor sets as the count increases.

For a measurement path $p$ containing $L_p$ links, the probe set comprises $L_p$ cyclic and $L_p-1$ linear probe configurations, requiring $U_p=2L_p(L_p-1)+2$ network link uses and $A_p=L_p-1$ additional Bell pairs. We define the nominal probe-resource cost as $c_p=U_p+A_p$, assigning equal unit weights to both resource types. The path-selection \ac{ILP} minimizes the total cost of the selected measurement paths subject to complete network link coverage. The reported nominal resource totals count one successful realization of each second-step probe and add two link uses for one calibration realization. This calibration term is independent of the path selection. The benchmark uses one cyclic configuration requiring two link uses on a directly monitored link. The direct linear configuration described in Section~\ref{subsec:general_probing_methods} uses one link generation. Retries and deliberate calibration discards contribute to the realized number of link-generation attempts.

The correctness of the minimum monitor count obtained in Algorithm~\ref{alg:min_monitor} and the resource optimality of the measurement path selection in Algorithm~\ref{alg:degree_placement} are formally established in Appendix~\ref{proofalg}.

\begin{figure*}
    \centering
    {\includegraphics[width=\textwidth]{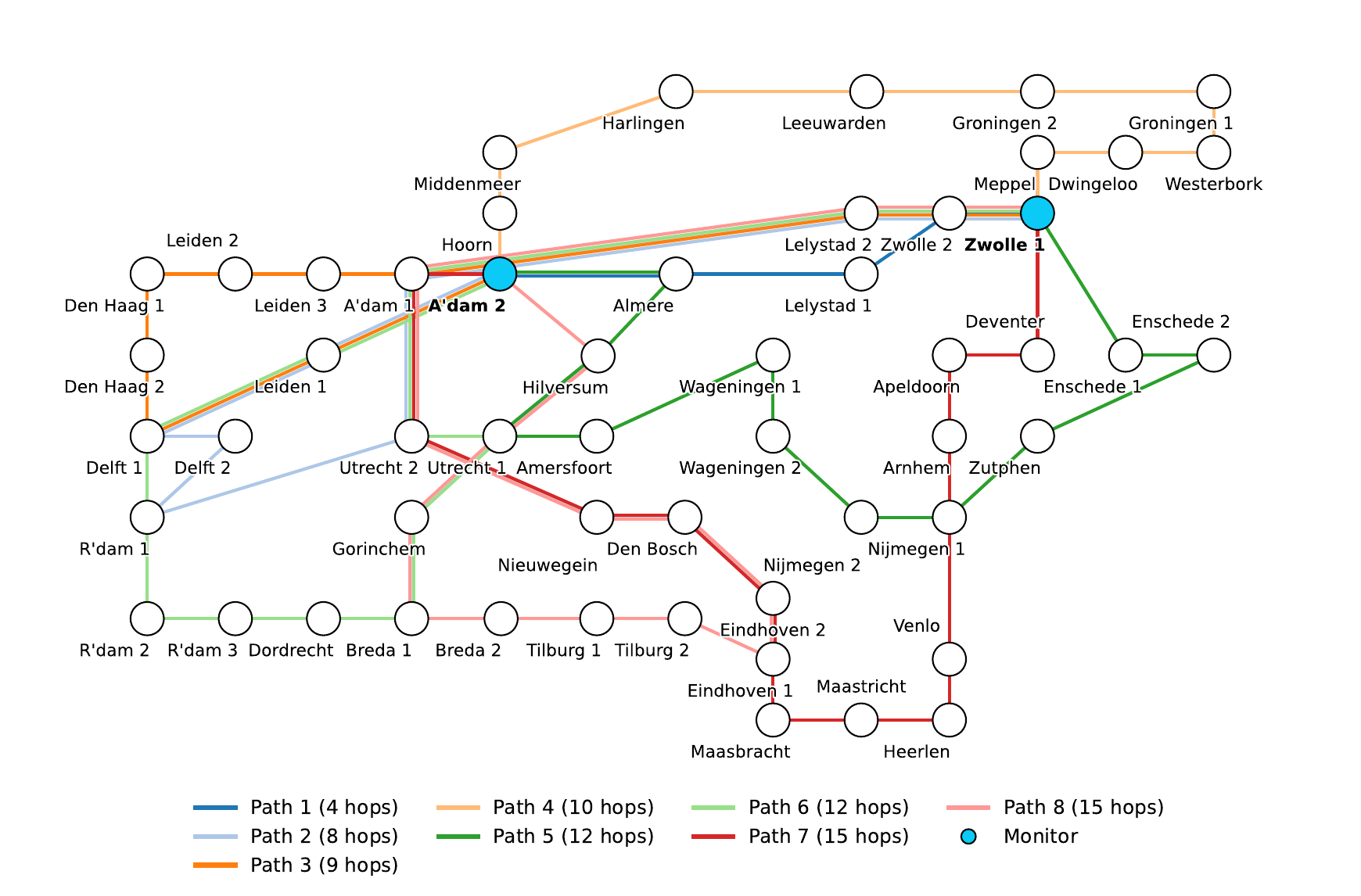}}
    \caption{Highest-degree placement of the minimum required two monitors in the SURFnet Core network. Monitors are located at A'dam 2 and Zwolle 1, with eight resource-optimal measurement paths for this monitor placement collectively covering all 64 network links. The calibration probe uses the link between A'dam 2 and Almere on Path~1.}
    \label{net2}
\end{figure*}
Fig.~\ref{net2} illustrates the minimum monitor configuration, with monitors placed at A'dam 2 and Zwolle 1. The resource-aware path selection identifies eight paths covering all 64 network links, with a maximum path length of 15 hops. The nominal cost includes $1846$ link uses and $77$ additional Bell pairs. The \ac{FIM} for the loss-free timing model has rank $117$ out of $117$, implying local identifiability at the evaluated parameter point in this benchmark~\cite{rothenberg1971identification}. The average link \ac{CRB} is $6.903\times10^{-4}$.

\begin{figure}[t!]
    \centering
    {\includegraphics[width=0.4\textwidth]{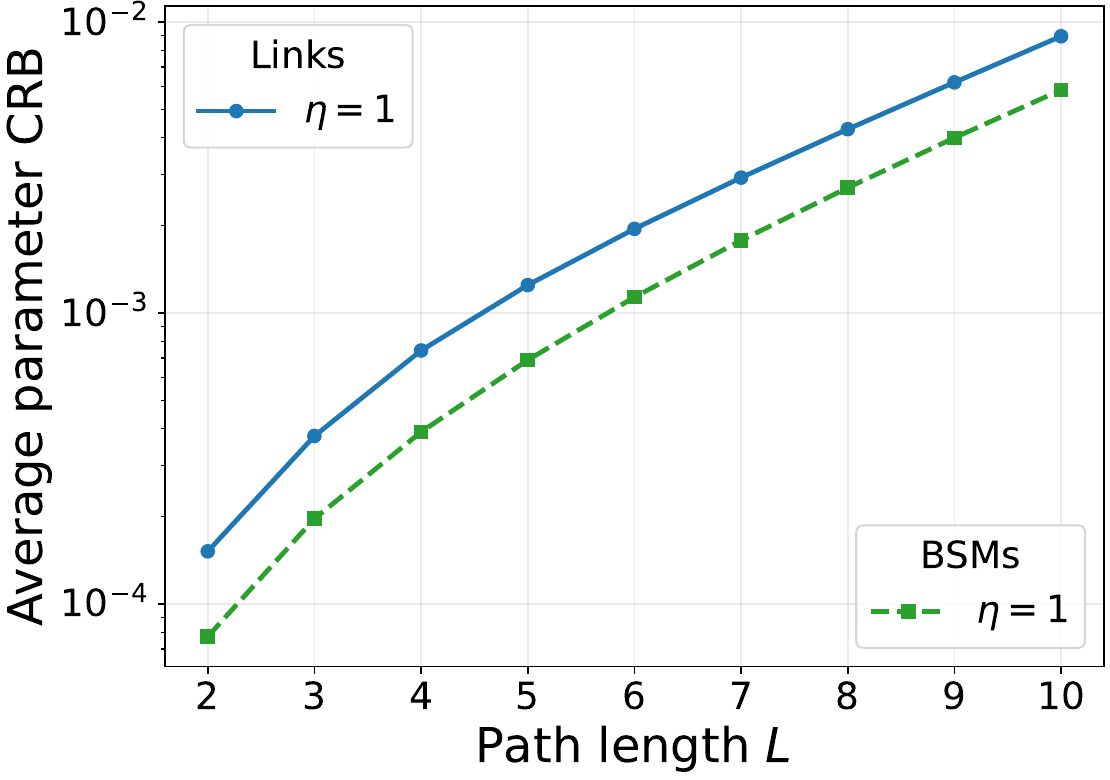}}
    \caption{Average \acp{CRB} of link and intermediate-node \ac{BSM} parameters versus path length $L$ under loss-free operation. Each path uses a total of $8000$ probe attempts across the $2L-1$ second-step probes and one shared $C_1$ calibration stream. The two calibration classes are equally likely. A link attempt takes $t_0$, and each second-step window contains one attempt. The effective monitor--intermediate pair rate is $0.006\,t_0^{-1}$.}
    \label{pathlen}
\end{figure}

We next investigate how path length affects estimation precision at a fixed total attempt budget. We use the same loss-free timing and calibration rules and allocate $8000$ probe attempts as evenly as possible across the $2L$ streams. Fig.~\ref{pathlen} shows that average link and intermediate-node \acp{CRB} increase over the considered path lengths. Longer paths accumulate more link, swapping, and memory errors and require more probe streams to share the budget. These observations motivate examining shorter measurement paths when placing monitors.

\begin{table*}
\centering
\caption{Highest-degree monitor placements and minimum-resource path selections for the SURFnet Core network. Nominal counts include two link uses for one calibration realization. The \acp{CRB} use the loss-free timing model with $q_k=\eta_k=1$, $M_k=1$ in Step~2, a first-slot discard probability of $1/2$ in Step~1, and a total of $10^6$ probe attempts. We set $w_k=0.94$, $b_j=0.97$, and $\Gamma_{\mathrm{pair}}=0.006\,t_0^{-1}$. Average link and intermediate-node \acp{CRB} are means of the corresponding diagonal entries of the inverse \ac{FIM}. The \ac{CRB} of the unknown intermediate-node rate $\Gamma$ is reported in units of $t_0^{-2}$. The average total \ac{CRB} is the trace of the inverse \ac{FIM} divided by $|E|+|V|-m+1$, using the dimensionless rate $\Gamma t_0$ for this aggregate.}
\label{tab:monitor_comparison}
\renewcommand{\arraystretch}{1.15}
\setlength{\tabcolsep}{2.3pt}
\small
\begin{tabular}{c c c c c c c c c c}
\hline
\textbf{Monitors} &
\textbf{Paths} &
\textbf{\shortstack{Max.\\hops}} &
\textbf{\shortstack{Link\\uses}} &
\textbf{\shortstack{Bell\\pairs}} &
\textbf{\shortstack{FIM\\rank}} &
\textbf{\shortstack{Avg. link\\CRB}} &
\textbf{\shortstack{Avg. BSM\\CRB}} &
\textbf{\shortstack{Rate\\CRB}} &
\textbf{\shortstack{Avg. total\\CRB}} \\
\hline
2 & 8 & 15 & 1846 & 77 & 117/117
& $6.903\times10^{-4}$
& $4.248\times10^{-4}$
& $9.791\times10^{-5}$
& $5.672\times10^{-4}$ \\

3 & 10 & 14 & 1494 & 69 & 116/116
& $5.411\times10^{-4}$
& $3.231\times10^{-4}$
& $9.911\times10^{-5}$
& $4.415\times10^{-4}$ \\

4 & 11 & 14 & 1340 & 64 & 115/115
& $4.716\times10^{-4}$
& $2.853\times10^{-4}$
& $9.312\times10^{-5}$
& $3.873\times10^{-4}$ \\

5 & 13 & 13 & 1068 & 62 & 114/114
& $2.593\times10^{-4}$
& $1.746\times10^{-4}$
& $9.179\times10^{-5}$
& $2.214\times10^{-4}$ \\

6 & 15 & 11 & 872 & 58 & 113/113
& $2.037\times10^{-4}$
& $1.383\times10^{-4}$
& $8.780\times10^{-5}$
& $1.749\times10^{-4}$ \\
\hline
\end{tabular}
\end{table*}

Table~\ref{tab:monitor_comparison} compares placements with two to six monitors. All placements achieve complete network link coverage. From two to six monitors, nominal link uses decrease from $1846$ to $872$, and additional Bell pairs decrease from $77$ to $58$. The maximum path length decreases from $15$ to $11$ hops even as the number of selected paths increases from $8$ to $15$.
In the precision benchmark, we estimate the 64 link parameters, the common intermediate-node memory decoherence rate $\Gamma$, and the swapping parameters of all non-monitor nodes. There are $64+(54-m)+1=119-m$ unknown parameters for $m$ monitors. The \acp{FIM} have full rank for all evaluated placements, with dimensions from $117$ for two monitors to $113$ for six.
From two to six monitors, the average link \ac{CRB} decreases from $6.903\times10^{-4}$ to $2.037\times10^{-4}$, a factor of approximately 3.39. Over the same range, the average intermediate-node \ac{BSM} and average total \acp{CRB} decrease by factors of approximately 3.07 and 3.24, respectively. The lowest rate \ac{CRB} is $8.780\times10^{-5}\,t_0^{-2}$ at six monitors.

We compare the highest-degree placement with one randomly selected two-monitor placement in Appendix~\ref{Additional Results}. The highest-degree placement uses approximately $45.8\%$ fewer nominal resources for this comparison. The random placement has an average link \ac{CRB} approximately 6.69 times that of the highest-degree placement.

Exhaustive candidate path enumeration can become computationally demanding for larger or denser networks. We also consider an approach combining \ac{BFS} and \ac{MCF} after monitor placement. \ac{BFS} finds shortest paths between monitors. For each physical link, we retain up to two shortest routes through that link from the \ac{MCF} searches across monitor pairs. After removing duplicates, we use the combined candidate set in the resource-minimization \ac{ILP} to select paths ensuring complete coverage. Appendix~\ref{Additional Results} compares the two approaches in terms of candidate counts and nominal resources.

\section{Conclusion}\label{sec:conclusion}

We developed cyclic and linear probes for multiparameter \ac{QNT} on monitor-to-monitor paths, including directly monitored single links. The probes establish global identifiability of link depolarization and intermediate-node swapping BSM parameters when the memory decoherence decay factors are known. Two heralded completion times of an eligible probe identify the common intermediate-node memory decoherence rate. Fixed-duration swapping stages and classical randomization then control the effective exposure of subsequent probe measurements. Heralded success statistics identify link generation success probabilities. We derived estimators and \ac{FIM} expressions that incorporate calibrated quantum measurement errors and used prescribed-exposure benchmarks to evaluate precision and finite-sample performance.

For SURFnet Core, two monitors suffice for complete link coverage. In the evaluated highest-degree placements, increasing the monitor count from two to six reduced the nominal link uses by approximately 53\%. Under the loss-free timing model, the average link and swapping \ac{BSM} \acp{CRB} decreased by factors of 3.39 and 3.07, respectively. The average link bound decreased at each step in the selected monitor sequence.

Future work will investigate alternative monitor placement and measurement path selection strategies based on different network requirements. Beyond the highest-degree placement considered in this work, monitor locations can be optimized to reduce path lengths, minimize probing overhead, or improve estimation precision. Future work will evaluate the finite-sample performance of the two-step protocol under loss and quantify how uncertainty in the first-step rate estimate affects the second-step randomization. Further directions include scalable candidate path generation, joint minimization of probe-resource cost and the \ac{CRB}, probe designs for dephasing-dominated memories, and relaxing the assumptions of homogeneous memory decoherence rates and shared noise parameters for local entangled-pair preparation and \acp{BSM}.

\appendices
\section{Proof of Path Identifiability}
\label{app:proof_path_identifiability}

We prove Theorem~\ref{thm:path_identifiability}.
\begin{proof}
For each probe $p$, its measurement distribution determines the effective observed parameter $\xi_p$. Since $\kappa_p$ is known and positive, $f_p(\boldsymbol{\alpha}_P)=\xi_p/\kappa_p$ in the absence of memory decoherence. For $L=1$, $f_{L_{\mathrm{dir}}}(\boldsymbol{\alpha}_P)=w_1$ gives the link parameter directly.

For $L\geq2$, define \mbox{$x_k=\log w_k$}, \mbox{$y_j=\log b_j$}, \mbox{$c_r=\log f_{C_r}(\boldsymbol{\alpha}_P)$}, and \mbox{$\ell_r=\log f_{L_r}(\boldsymbol{\alpha}_P)$}.
Following~\eqref{eq:cyclic_first} and \eqref{eq:cyclic_last}, the two endpoint cyclic probes $C_1$ and $C_L$ yield
\begin{equation}
    c_1=2x_1+y_1 \quad \text{and} \quad c_L=2x_L+y_{L-1},
    \label{c1cl}
\end{equation}
while the remaining cyclic probes yield
\begin{equation}
c_r
=
2\sum_{k=1}^{r}x_k
+
2\sum_{j=1}^{r-1}y_j
+
y_r,
\label{eq:cyclic_log}
\end{equation}
for $r=2,\ldots,L-1$.
Similarly, following~\eqref{eq:linear_general}, the linear probes satisfy
\begin{equation}
\ell_r
=
\sum_{k=1}^{L}x_k
+
\sum_{j=1}^{L-1}y_j
+
2y_r,
\quad \text{ for }r=1,\ldots,L-1.
\label{eq:linear_log}
\end{equation}

Using the $(L-1)$-th cyclic probe together with the endpoint cyclic probe $C_L$ gives
\begin{equation}
\frac{c_{L-1}+c_L}{2}
=
\sum_{k=1}^{L}x_k
+
\sum_{j=1}^{L-1}y_j.
\label{eq:cyclic_combination}
\end{equation}
Subtracting \eqref{eq:cyclic_combination} from
\eqref{eq:linear_log} yields
\begin{equation}
y_r
=
\frac{1}{2}
\left(
\ell_r-\frac{c_{L-1}+c_L}{2}
\right),
\quad r=1,\ldots,L-1.
\label{eq:recover_b}
\end{equation}
Thus, all $L-1$ \ac{BSM} parameters are uniquely
determined.

Once the \ac{BSM} parameters are known, the link parameters can be recovered sequentially. The endpoint cyclic probes $C_1$ and $C_L$ yield
\begin{equation}
x_1
=
\frac{c_1-y_1}{2}
\label{eq:recover_x1}
\end{equation}
and
\begin{equation}
x_L
=
\frac{c_L-y_{L-1}}{2},
\label{eq:recover_xL}
\end{equation}
respectively.
For $r=2,\ldots,L-1$, subtracting two consecutive cyclic probe equations following~\eqref{c1cl} and \eqref{eq:cyclic_log} gives
\begin{equation}
c_r-c_{r-1}
=
2x_r+y_{r-1}+y_r,
\end{equation}
which yields
\begin{equation}
x_r
=
\frac{c_r-c_{r-1}-y_{r-1}-y_r}{2}.
\label{eq:recover_xr}
\end{equation}

These recovery relations hold for all $L\geq2$, including the two-link case, for which the intermediate recovery relations are absent. Since the logarithmic transformation is one-to-one for $w_k\in(0,1)$ and $b_j\in(0,1]$, all elements of $\boldsymbol{\alpha}_P$ are uniquely determined from the $2L-1$ probe observations and the original parameter vector $\boldsymbol{\alpha}_P$ is globally identifiable from the probe set $\mathcal{P}_P$. Equivalently, the probe parameter exponent matrix $\mathbf{A}_P\in \mathbb{Z}^{(2L-1)\times(2L-1)}$, whose rows contain the exponents $a_{p,k}$ and $c_{p,j}$ associated with each probe, has full column rank and is, therefore, nonsingular.
\end{proof}

\section{Proof of Decoherence Identifiability}
\label{app:proof_decoherence_identifiability}

We prove Theorem~\ref{thm:decoherence_identifiability}.
\begin{proof}
For the two success classes $p_i \in \mathcal{P}_{P}^{(1)}$ of $p_\star$, the measurement distributions determine the effective observed parameters
\begin{equation}
\xi_{p_i} = \kappa_{p_\star} f_{p_\star}(\boldsymbol{\alpha})
e^{-\Gamma_{p_\star}T_{p_i}}, \qquad i\in\{1,2\},
\end{equation}
with the distinct exposure times in~\eqref{eq:effectiveDecoherenceTime1}. Their ratio yields
\begin{equation}
    \frac{\xi_{p_1}}{\xi_{p_2}} = e^{-\Gamma_{p_\star} (T_{p_1} - T_{p_2})},
\end{equation}
canceling the common link, swapping \ac{BSM}, and readout factors. Since the initiating monitor's rate $\Gamma_{m(p_{\star})}$ is known, this ratio determines
\begin{equation}
\Gamma =
\frac{\log(\xi_{p_1}/\xi_{p_2})}{T_{p_2}-T_{p_1}}
-\Gamma_{m(p_\star)}.
\label{eq:recover_gamma}
\end{equation}

With $\Gamma$ known, the second-step measurement distributions determine the effective observed parameters conditional on the timing records and the applied randomization. From~\eqref{eq:effectiveObservedParameter}, removing the known factors yields
\begin{equation}
f_p(\boldsymbol{\alpha}_P)
=\frac{\xi_{p,i}}{\kappa_p c_i}e^{\Gamma_p\tau_{p,i}},
\qquad p\in\mathcal{P}_P^{(2)}.
\end{equation}
Theorem~\ref{thm:path_identifiability} then recovers $\boldsymbol{\alpha}_P$ from these parameters, including the directly monitored single-link case.
\end{proof}

\section{Proof of Loss Identifiability}
\label{app:proof_loss_identifiability}
We prove Theorem~\ref{thm:loss_identifiability}.
\begin{proof}

For each second-step probe $p$, its heralded success statistics determine $s_p$. For $L=1$, the direct linear probe gives $\eta_1=s_{L_{\mathrm{dir}}}$. A direct cyclic probe would give $s_{C_{\mathrm{dir}}}=\eta_1^2$.

For $L\geq2$, cyclic probe $C_r$ requires two successful entanglement generations over each of the first $r$ links. Following
\eqref{eq:probe_success}, the second-step success probability is
\begin{equation}
s_{C_r}
=
\prod_{k=1}^{r}\eta_k^2,
\label{eq:cyclic_loss_general}
\end{equation}
for $r=1,\ldots,L-1$.
The cyclic probe $C_L$ uses link $e_L$ twice, having success probability $s_{C_L}=\eta_L^2$. Hence, the link generation success probabilities are recovered as
\begin{equation}
\eta_1=\sqrt{s_{C_1}}, \quad
\eta_L=\sqrt{s_{C_L}},
\end{equation}
and
\begin{equation}
\eta_r
=
\sqrt{\frac{s_{C_r}}{s_{C_{r-1}}}},
\end{equation}
for $r=2,\ldots,L-1$.
Since the link success probabilities are positive, these solutions are unique. Thus, the link loss parameters are globally identifiable from the heralded success statistics.
\end{proof}

\section{Estimator Derivations}
\label{app:mle}

We derive the estimates of the effective observed parameters and physical-parameter estimators used in Section~\ref{subsec:mle}. The count formulas apply to groups with a common modeled effective observed parameter, including each first-step class and each second-step probe in the fixed-rate fit. The likelihood~\eqref{eq:measurement_likelihood} uses the realization-specific effective observed parameters when fitting the true rate jointly with the other parameters.

\subsection{Cyclic Probes}

For $N$ successful Bell readouts with common effective observed parameter $\xi$, of which $N_{00}$ give $\Phi^{+}$, the likelihood is proportional to
\begin{equation}
\left(\frac{1+3\xi}{4}\right)^{N_{00}}
\left(\frac{1-\xi}{4}\right)^{N-N_{00}}.
\label{eq:app_cyclic_likelihood}
\end{equation}
The derivative of its log is
\begin{equation}
\frac{3N_{00}}{1+3\xi}-\frac{N-N_{00}}{1-\xi}.
\label{eq:app_cyclic_score}
\end{equation}
For $N>0$ the log-likelihood is strictly concave on the interior of the probability domain. Setting the score to zero gives~\eqref{eq:mle_cyclic_theta}, with the count formula also yielding the probability-domain boundary estimates for $N_{00}=0$ or $N_{00}=N$. For a specified closed interval of physically attainable effective observed parameters, the scalar \ac{MLE} is the count estimate clipped to that interval. A joint physical-parameter fit uses the constraints connecting these parameters.

\subsection{Linear Probes}

For $N$ successful pairs of local $Z$ readouts with common effective observed parameter $\xi$, of which $N_{\mathrm{same}}$ have equal outcomes, the likelihood is proportional to
\begin{equation}
\left(\frac{1+\xi}{4}\right)^{N_{\mathrm{same}}}
\left(\frac{1-\xi}{4}\right)^{N-N_{\mathrm{same}}}.
\label{eq:app_linear_likelihood}
\end{equation}
Its log has derivative
\begin{equation}
\frac{N_{\mathrm{same}}}{1+\xi}
-\frac{N-N_{\mathrm{same}}}{1-\xi}.
\label{eq:app_linear_score}
\end{equation}
Setting the score to zero gives~\eqref{eq:mle_linear_theta}, with the endpoint counts and clipping handled as for cyclic probes. Both formulas estimate the effective observed parameter.

\subsection{Estimation of Physical Parameters}

For the two first-step classes $p_1$ and $p_2$, let $\widetilde{\xi}_{p_1}$ and $\widetilde{\xi}_{p_2}$ be their estimates of the effective observed parameters, from~\eqref{eq:mle_cyclic_theta} or~\eqref{eq:mle_linear_theta} according to the probe. When both estimates are positive and each class has been observed, the ratio estimate is
\begin{equation}
\widehat{\Gamma}
=
\max\!\left\{
0,\
\frac{\log(\widetilde{\xi}_{p_1}/\widetilde{\xi}_{p_2})}
{T_{p_2}-T_{p_1}}
-\Gamma_{m(p_\star)}
\right\}.
\label{eq:mle_gamma}
\end{equation}
The maximization with zero imposes the physical rate bound in this plug-in estimator. If the ratio is undefined or the implied common amplitude is inadmissible, the two class likelihoods can be fit jointly with a nonnegative rate and a physical common amplitude. The amplitude contains the same link, swapping and monitor readout factors in both classes, as in~\eqref{eq:recover_gamma}. Both classes are required for estimating the rate from the two exposures.

For the second-step inverse, define $\widehat{\Gamma}_p$ by substituting $\widehat{\Gamma}$ into the applicable pair rate $\Gamma_p$. The programmed randomization yields the modeled common effective observed parameter $\kappa_p e^{-\widehat{\Gamma}_pT_p}f_p(\boldsymbol{\alpha})$ when the rate is fixed at $\widehat{\Gamma}$. Thus the resulting plug-in estimate of the effective probe parameter is
\begin{equation}
\widehat f_p
=
\frac{\widetilde{\xi}_p}{\kappa_p}\,
e^{\widehat{\Gamma}_p T_p}.
\label{eq:mle_fp}
\end{equation}
The effect of monitor readout errors is included in $\kappa_p$. The timing-dependent likelihood uses the physical times and the same programmed coefficients when the rate is varied.

For a single-link path, $T_{L_{\mathrm{dir}}}=0$ and~\eqref{eq:mle_fp} directly estimates $w_1$. For a path with $L\geq2$, define $\widehat c_r=\log\widehat f_{C_r}$ and $\widehat\ell_r=\log\widehat f_{L_r}$. The inverse from Appendix~\ref{app:proof_path_identifiability} gives
\begin{equation}
\widehat y_r=
\frac{1}{2}\left(
\widehat\ell_r-\frac{\widehat c_{L-1}+\widehat c_L}{2}
\right),\qquad r=1,\ldots,L-1,
\label{eq:mle_yj}
\end{equation}
and
\begin{align}
\widehat x_1 &= \frac{\widehat c_1-\widehat y_1}{2},
\label{eq:mle_x1}\\
\widehat x_r &= \frac{\widehat c_r-\widehat c_{r-1}-\widehat y_{r-1}-\widehat y_r}{2},
\quad r=2,\ldots,L-1,
\label{eq:mle_xr}\\
\widehat x_L &= \frac{\widehat c_L-\widehat y_{L-1}}{2}.
\label{eq:mle_xL}
\end{align}
The physical estimates are $\widehat w_k=e^{\widehat x_k}$ and $\widehat b_j=e^{\widehat y_j}$. These formulas use positive probe estimates and require the inverse to lie in the admissible domain. If the inverse is inadmissible, or if measurements on overlapping paths constrain the same parameters, the relevant likelihood can be maximized numerically with $w_k\in(0,1)$, $b_j\in(0,1]$ and $\Gamma\geq0$. For fixed-rate inference, the inverse is a conditional \ac{MLE} when it attains the separate probe likelihood maxima and lies in the domain. For joint inference in the two-step protocol, the conditional likelihood in~\eqref{eq:measurement_likelihood} accounts for the exposure of each realization.

\subsection{Estimation of Link Loss Parameters}

For a second-step probe $p$, the likelihood of $N_p$ heralded successes in $N_p^{\mathrm{att}}$ attempts is
\begin{equation}
\mathcal L_p(s_p)
=
\binom{N_p^{\mathrm{att}}}{N_p}
s_p^{N_p}(1-s_p)^{N_p^{\mathrm{att}}-N_p}.
\label{eq:app_loss_likelihood}
\end{equation}
Its log has derivative $N_p/s_p-(N_p^{\mathrm{att}}-N_p)/(1-s_p)$. The maximum over $s_p\in[0,1]$ gives~\eqref{eq:mle_probe_success}, including the endpoint cases. For a single-link path, $\widehat{\eta}_1=\widehat{s}_{L_{\mathrm{dir}}}$. For $L\geq2$, using only the cyclic probes and the inverse relations in Theorem~\ref{thm:loss_identifiability} gives
\begin{align}
\widehat\eta_1&=\sqrt{\widehat s_{C_1}},\qquad
\widehat\eta_L=\sqrt{\widehat s_{C_L}},
\label{eq:app_mle_eta_endpoints}\\
\widehat\eta_r&=\sqrt{\frac{\widehat s_{C_r}}{\widehat s_{C_{r-1}}}},
\qquad r=2,\ldots,L-1.
\label{eq:app_mle_eta_intermediate}
\end{align}
These are joint \acp{MLE} for the cyclic-only observation model when the inverse is well defined and admissible. With all second-step probe configurations, maximizing the product of~\eqref{eq:app_loss_likelihood} gives~\eqref{eq:joint_mle_eta}. The first-step class counts follow the distinct heralding model in Section~\ref{subsec:mle}.

\section{Fisher Information Derivations}
\label{app:fim}

For a successful realization $i$ of probe $p$, the classical \ac{FIM} follows by applying the chain rule to~\eqref{eq:fim_definition}. With timing and programmed randomization fixed,
\begin{equation}
\begin{aligned}
\frac{\partial \xi_{p,i}}{\partial\beta_P^\mu}
&=\kappa_p c_i\,\frac{\partial\theta_{p,i}}{\partial\beta_P^\mu}\\
&=\xi_{p,i}\,u_{p,i,\mu},
\end{aligned}
\label{eq:probe_gradient}
\end{equation}
where $u_{p,i,\mu}$ is the $\mu$-th component of~\eqref{eq:probe_sensitivity_vector}. The derivative with respect to $\Gamma$ therefore uses $-\tau_{p,i}\,\partial\Gamma_p/\partial\Gamma$ as the logarithmic sensitivity. The factor $\kappa_p c_i$ enters each probability derivative.

\subsection{Cyclic Probes}

Let $\xi=\xi_{p,i}$. The four Bell probabilities in~\eqref{eig} have derivatives with respect to $\xi$ of $3/4,-1/4,-1/4,-1/4$. Their scalar Fisher information is
\begin{equation}
\frac{9}{4(1+3\xi)}+\frac{3}{4(1-\xi)}
=
\frac{3}{(1+3\xi)(1-\xi)}.
\label{eq:app_cyclic_general}
\end{equation}
Combining this factor with~\eqref{eq:probe_gradient} gives the cyclic entries of~\eqref{eq:probe_fim_outer_product}. For the pre-readout Werner state, the same eigenvalue calculation with $\theta_{p,i}$ in place of $\xi_{p,i}$ gives its \ac{QFIM}, using $\partial\theta_{p,i}/\partial\beta_P^\mu$. The Bell eigenbasis is parameter-independent, so the recorded Bell statistics attain the \ac{QFIM} of the effective Werner state with parameter $\xi_{p,i}$.

\subsection{Linear Probes}

The four local $Z$ readout probabilities have derivatives with respect to $\xi$ of $1/4$ for the equal outcomes and $-1/4$ for the unequal outcomes. Their scalar Fisher information is
\begin{equation}
\frac{1}{2(1+\xi)}+\frac{1}{2(1-\xi)}
=\frac{1}{1-\xi^2}.
\label{eq:app_Lr_general}
\end{equation}
Thus the entries of the classical \ac{FIM} for linear probes follow from~\eqref{eq:probe_fim_outer_product} with this factor. A joint Bell measurement on the effective Werner state yields the larger scalar Fisher information given by~\eqref{eq:app_cyclic_general} for $0<\xi<1$.

For clarity, writing $S_{p,i}=K_p(\xi_{p,i})\xi_{p,i}^{\,2}$ and $D_{p,i}=\tau_{p,i}\,\partial\Gamma_p/\partial\Gamma$, the same expression gives all entries for both probe types,
\begin{align}
F_{w_kw_l}^{(p,i)} &= S_{p,i}\frac{a_{p,k}a_{p,l}}{w_k w_l},&
F_{w_kb_j}^{(p,i)} &= S_{p,i}\frac{a_{p,k}c_{p,j}}{w_k b_j},\\
F_{b_jb_h}^{(p,i)} &= S_{p,i}\frac{c_{p,j}c_{p,h}}{b_j b_h},&
F_{w_k\Gamma}^{(p,i)} &= -S_{p,i}\frac{a_{p,k}D_{p,i}}{w_k},\\
F_{b_j\Gamma}^{(p,i)} &= -S_{p,i}\frac{c_{p,j}D_{p,i}}{b_j},&
F_{\Gamma\Gamma}^{(p,i)} &= S_{p,i} D_{p,i}^{\,2}.
\label{eq:app_fim_entries}
\end{align}
The multiplicities are specified by the probe constructions in Section~\ref{sec:probe_construction}. In the fixed-exposure benchmark, $c_i=\kappa_p=1$ and the derivative with respect to the benchmark's common effective pair rate uses the prescribed physical storage time.

\section{Correctness and Optimality Analysis of the Proposed Algorithms}
\label{proofalg}

This appendix establishes the correctness and optimality properties of the proposed monitor placement and measurement path selection algorithms. We first establish the existence of edge-containing paths in biconnected blocks in Lemma~\ref{lem:edge_containing_path}, which provides the basis for proving the minimum monitor requirement for complete network link coverage in Theorem~\ref{thm:min_monitor}. We then establish the degree-based placement and fixed-placement resource-optimality
guarantees in Proposition~\ref{prop:degree_placement}.

\begin{lemma}
\label{lem:edge_containing_path}
Let $B$ be a biconnected block containing at least three vertices. For any distinct vertices $u,v\in V(B)$ and any edge $e\in E(B)$, there exists a simple $u$--$v$ path containing $e$.
\end{lemma}

\begin{IEEEproof}
Let $e=\{a,b\}$ and construct $B'$ by subdividing $e$ with a new vertex $z$:
\begin{equation}
E(B')=(E(B)\setminus\{e\})
\cup\{\{a,z\},\{z,b\}\}.
\end{equation}
Subdivision preserves biconnectivity, so $B'$ is 2-vertex-connected. By the fan lemma \cite{bondy2008graph}, there exist internally vertex-disjoint paths $P_{zu}$ and $P_{zv}$ from $z$ to $u$ and $v$, respectively, such that
\begin{equation}
V(P_{zu})\cap V(P_{zv})=\{z\}.
\end{equation}
Since $\deg_{B'}(z)=2$, these paths must use different edges incident to $z$.

Let $P_{zu}^{-1}$ denote the reverse of the path $P_{zu}$, traversed from $u$ to $z$. The concatenation of $P_{zu}^{-1}$ and $P_{zv}$ therefore forms a simple $u$--$v$ path containing the subpath $a-z-b$ (or its reverse). Replacing this subpath with $e$ produces a simple $u$--$v$ path in $B$ containing $e$.
\end{IEEEproof}

\begin{theorem}
\label{thm:min_monitor}
Let $G=(V,E)$ be a finite, connected, undirected graph with $|V|\geq3$. 
Consider the monitoring model in which every link must lie on a simple path between two distinct monitors with no intermediate monitor. Then the minimum number of monitors required for complete network link coverage is
\begin{equation}
m_{\min}=\max\{2,|\mathcal L|+r\},
\label{eq:min_monitor_optimal}
\end{equation}
which Algorithm~\ref{alg:min_monitor} computes, where $\mathcal L$ is the set of leaf nodes and $r$ is the number of leaf blocks whose non-articulation nodes contain no leaf node.
\end{theorem}

\begin{IEEEproof}
We establish necessity and sufficiency.

\textit{Necessity:}
At least two distinct monitors are required. Moreover, every leaf node must be a monitor because its single incident edge must lie on a measurement path, and a degree-one vertex can appear on a simple path only as an endpoint.
Thus, $\mathcal L\subseteq M$.

Consider a leaf block $B$ with unique articulation point $a_B$ and region $R_B=V(B)\setminus\{a_B\}$. If $M\cap R_B=\emptyset$, no simple monitor-to-monitor path can cover an edge of $B$, since entering and leaving $B$ would require revisiting $a_B$. Therefore,
\begin{equation}
M\cap R_B\neq\emptyset,
\quad \forall B\in\mathcal B_{\mathrm{leaf}}.
\end{equation}

The regions $R_B$ are pairwise disjoint. Those containing leaf nodes already satisfy this requirement, while each of the remaining $r$ regions requires an additional monitor. Hence,
\begin{equation}
|M|\geq\max\{2,|\mathcal L|+r\}.
\label{eq:monitor_lower_bound}
\end{equation}

\textit{Sufficiency:}
If $G$ has no articulation points, then $G$ is biconnected. By Lemma~\ref{lem:edge_containing_path}, every edge belongs to a simple path between any two distinct monitors. Hence, two monitors are sufficient for complete network link coverage.

Now suppose that $G$ has articulation points. Construct $M^*$ by selecting all leaf nodes and one vertex from $R_B$ for each leaf block whose region contains no leaf node. Since these regions are pairwise disjoint,
\begin{equation}
|M^*|=|\mathcal L|+r.
\end{equation}

Let $T$ be the block-cut tree of $G$, and consider an arbitrary edge $e$ belonging to block $B_e$. If $B_e$ is a leaf block, let $s$ be its selected monitor and $a$ its unique articulation point. If $B_e$ contains at least three vertices,
Lemma~\ref{lem:edge_containing_path} guarantees the existence of a simple $s$--$a$ path containing $e$. If $B_e$ is a bridge block, this path consists of the edge $e$ itself.

Since $T$ contains at least two leaf blocks, choose a second leaf block $B'$ with selected monitor $s'$. The unique route from $B_e$ to $B'$ in $T$ passes through blocks joined at articulation points. Concatenating a simple path between the entry and exit articulation points of each intervening block, and a simple path from the articulation point of $B'$ to $s'$, extends the $s$--$a$ path to $s'$. Distinct blocks share only articulation points, so the result is a simple path. Consequently, $e$ lies on a simple path between two monitors. If $B_e$ is an internal block, choose two distinct articulation points $a,b\in V(B_e)$ leading to different branches of $T-B_e$. Each branch contains a leaf block with a selected monitor, denoted by $s_a$ and $s_b$.

If $B_e$ has at least three vertices, Lemma~\ref{lem:edge_containing_path} gives a simple $a$--$b$ path $P_{ab}$ containing $e$. If $B_e$ is a bridge block, then $a$ and $b$ are its two endpoints and $P_{ab}=e$. The corresponding disjoint branches of $T$ provide paths $P_{s_a a}$ and $P_{b s_b}$. Therefore,
\begin{equation}
P=P_{s_a a}\circ P_{ab}\circ P_{b s_b}
\end{equation}
is a simple monitor-to-monitor path containing $e$. In either case, if the constructed path contains intermediate monitors, it can be partitioned at those monitors into valid measurement paths. One of these subpaths contains $e$. Since $e$ is arbitrary, every edge belongs to a valid measurement path. Thus, $M^*$ achieves complete network link coverage with $|\mathcal L|+r$ monitors. Together with the biconnected case and the lower bound in \eqref{eq:monitor_lower_bound}, this establishes
\begin{equation}
m_{\min}=\max\{2,|\mathcal L|+r\}.
\end{equation}
Hence, Algorithm~\ref{alg:min_monitor} returns the globally minimum monitor count
under the stated monitoring model.
\end{IEEEproof}

\noindent\textit{Remark:}
Every leaf block of $G$ is either a bridge block, whose
non-articulation node has degree one and is therefore a leaf node, or a block with at least three vertices, all of degree at least two, which contains no leaf node. Since each leaf node lies in exactly one bridge leaf block, $|\mathcal{L}|+r$ equals the number of leaf blocks of $G$. Hence, $m_{\min}=\max\{2,\text{number of leaf blocks of }G\}$.

\begin{proposition}
\label{prop:degree_placement}
Let $G=(V,E)$ be a finite, connected, undirected graph with $|V|\geq3$, and let $m_{\min}\leq m\leq |V|$. Algorithm~\ref{alg:degree_placement} selects a monitor set $M^*$ that maximizes the total node degree among all feasible $m$-monitor placements, i.e., placements containing every leaf node and at least one non-articulation node of each leaf block. For this fixed monitor placement, assuming complete enumeration of valid measurement paths and an optimal \ac{ILP} solution, the algorithm achieves complete network link coverage with minimum total probe-resource cost among feasible path selections for $M^*$.
\end{proposition}

\begin{IEEEproof}
Let $\mathcal{M}_m$ denote the set of all feasible $m$-monitor placements.

Algorithm~\ref{alg:degree_placement} examines every placement $M\in\mathcal{M}_m$ and evaluates its total node degree,
\begin{equation}
D(M)=\sum_{v\in M}\deg_G(v).
\end{equation}
The algorithm selects
\begin{equation}
M^*\in\arg\max_{M\in\mathcal{M}_m}D(M).
\end{equation}
Therefore, $M^*$ maximizes the total node degree among all feasible $m$-monitor placements.

The sufficiency argument in the proof of Theorem~\ref{thm:min_monitor} requires only that the monitor set contain every leaf node and at least one non-articulation node of each leaf block, and handles intermediate monitors by partitioning the constructed
paths. Therefore, this argument applies to any feasible $m$-monitor placement, including $M^*$. Hence, every edge of $G$ belongs to at least one valid measurement path between monitors in $M^*$. Consequently, complete enumeration of valid measurement paths yields a candidate set capable of covering every network link.

For the fixed monitor placement $M^*$, let $\mathcal{P}(M^*)$ denote the complete candidate path set. In the SURFnet benchmark, the probe-resource cost for a path $p$ containing $L_p$ links is
\begin{equation}
c_p=2L_p(L_p-1)+L_p+1,
\end{equation}
accounting for network link uses and additional locally prepared Bell pairs. The path-selection \ac{ILP} minimizes
\begin{equation}
\sum_{p\in\mathcal{P}(M^*)}c_p x_p
\end{equation}
subject to the constraint that every network link belongs to at least one selected path. The SURFnet benchmark counts one calibration realization as two nominal link uses. This fixed accounting term is independent of the chosen path set and leaves the \ac{ILP} optimum unchanged. The resource proof uses the nominal probe counts, excluding probabilistic retries and deliberate calibration discards.

Since all valid measurement paths are enumerated, every feasible path selection corresponds to a feasible binary solution of the \ac{ILP}, and vice versa. Hence, an optimal \ac{ILP} solution achieves the minimum total probe-resource cost among all feasible path selections for $M^*$.

Therefore, Algorithm~\ref{alg:degree_placement} selects a degree-optimal monitor placement among feasible placements and achieves complete network link coverage with minimum total probe-resource cost for that fixed placement.
\end{IEEEproof}

\section{Additional Results}
\label{Additional Results}

This appendix presents additional results for the SURFnet Core network.
\begin{figure*}
    \centering
    {\includegraphics[width=\textwidth]{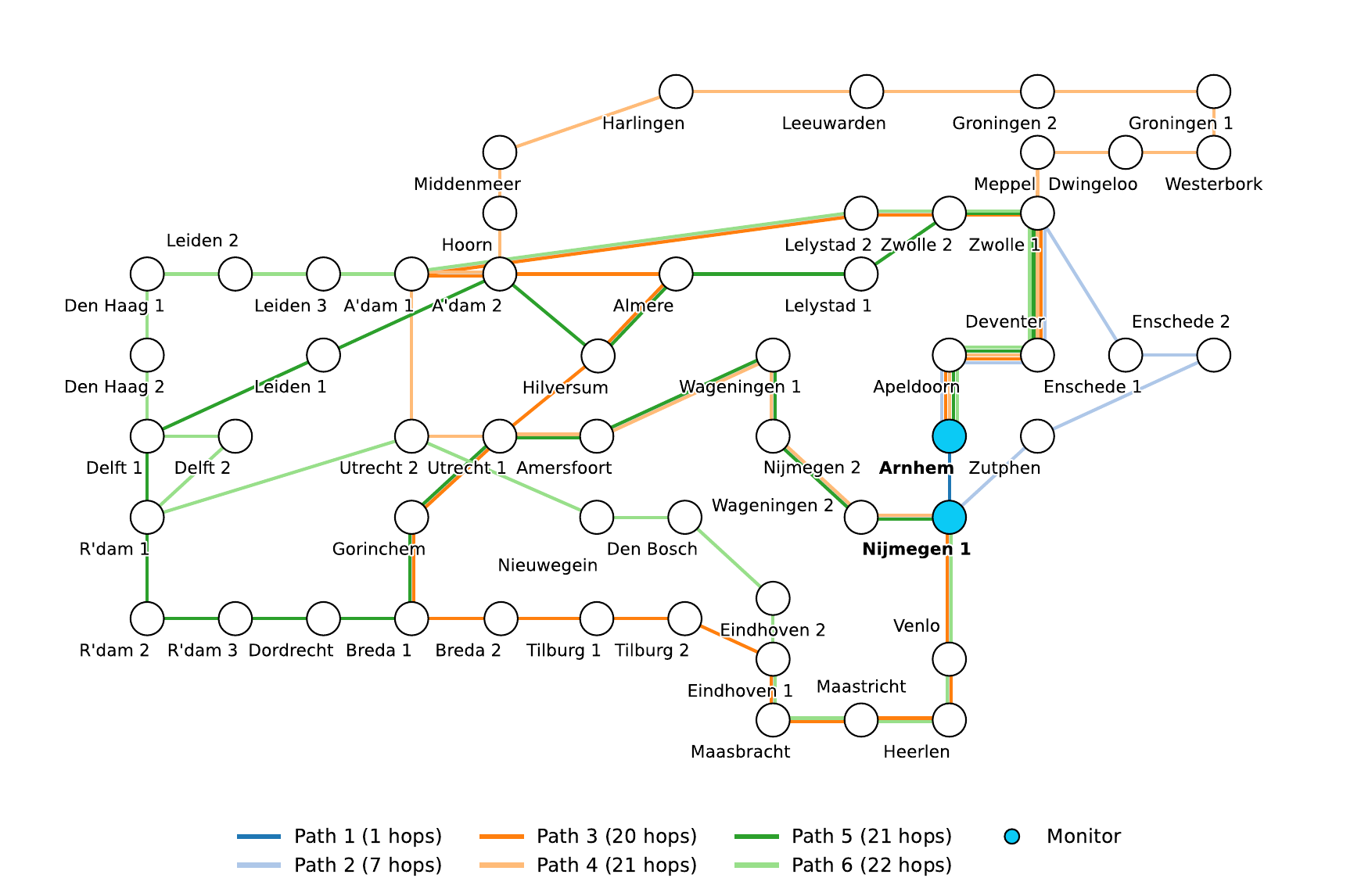}}
    \caption{Random two-monitor placement and resource-minimizing measurement-path selection for the SURFnet Core network. Monitors are placed at Arnhem and Nijmegen 1, and six measurement paths are selected to achieve complete coverage of all 64 network links. The calibration probe uses the link between Arnhem and Apeldoorn on Path~2.}
    \label{net22}
\end{figure*}

The random placement in Fig.~\ref{net22} selects Arnhem and Nijmegen 1. The two monitors are adjacent, with Path~1 consisting of the single link between them. Consequently, covering the remaining network links requires longer measurement paths through the network. Its six measurement paths cover all $64$ links and span up to $22$ hops. Its nominal resource cost is $3548$, compared with $1923$ for the highest-degree placement in Table~\ref{tab:monitor_comparison}, a reduction of approximately $45.8\%$.

Under the loss-free timing model, the random placement yields a full-rank \ac{FIM} and an average link \ac{CRB} of $4.616\times10^{-3}$. The highest-degree placement yields an average link \ac{CRB} of $6.903\times10^{-4}$, a factor of approximately 6.69 lower. The rate for the direct cyclic probe between Arnhem and Nijmegen~1 is calibrated from the two monitor memory rates. The calibration stream uses a cyclic probe on the Arnhem--Apeldoorn link, where Apeldoorn is an intermediate node.

To assess the effect of restricting candidate path generation, we compare exhaustive enumeration with \ac{BFS}+\ac{MCF}. Both methods use the same highest-degree monitor placements and resource-minimization \ac{ILP}. Exhaustive enumeration minimizes resource cost over all valid paths for a fixed monitor placement. The \ac{BFS}+\ac{MCF} optimum is over its generated candidate set. For the SURFnet Core topology, \ac{BFS}+\ac{MCF} reduces the number of candidate paths by up to $90.9\%$. Table~\ref{path_generation_comparison} shows equal nominal resource costs for six monitors and slightly higher costs with \ac{BFS}+\ac{MCF} for two through five monitors. The comparison measures candidate-set size and nominal resources. Runtime also depends on the cost of generating the candidates.

\begin{table}[t]
\centering
\caption{Comparison of exhaustive and \ac{BFS}+\ac{MCF} candidate path generation for SURFnet Core. Nominal costs include two link uses for one calibration realization.}
\label{path_generation_comparison}
\renewcommand{\arraystretch}{1.15}
\setlength{\tabcolsep}{3pt}
\begin{tabular}{|c|cc|cc|}
\hline
\textbf{Monitors} &
\multicolumn{2}{c|}{\textbf{Candidates}} &
\multicolumn{2}{c|}{\textbf{Resource Cost}} \\
\cline{2-5}
 & \textbf{Exh.} & \textbf{BFS+MCF}
 & \textbf{Exh.} & \textbf{BFS+MCF} \\
\hline
2 & 132 & 12 & 1923 & 1924 \\
3 & 114 & 23 & 1563 & 1564 \\
4 & 75 & 24 & 1404 & 1417 \\
5 & 51 & 24 & 1130 & 1147 \\
6 & 26 & 23 & 930 & 930 \\
\hline
\end{tabular}
\end{table}

\section*{AI Usage Disclosure}
The authors used OpenAI Codex to assist with wording and organization in the abstract, main text, and appendices, and to check consistency between the protocol, derivations, and numerical descriptions. The authors are responsible for the scientific content and final presentation.

\bibliographystyle{IEEEtran}
\bibliography{bibliography}

@IEEEtranBSTCTL{IEEEexample:BSTcontrol,
  CTLdash_repeated_names = "no"
}

@inproceedings{raghunadhan2024optimal,
  title={Optimal Monitor Placement in Quantum Network Tomography},
  author={Raghunadhan, Athira Kalavampara and De Andrade, Matheus Guedes and Towsley, Don and Dey, Indrakshi and Kilper, Daniel and Marchetti, Nicola},
  booktitle={2024 IEEE International Conference on Quantum Computing and Engineering (QCE)},
  volume={2},
  pages={370--371},
  year={2024},
  organization={IEEE}
}

@book{wilde2013quantum,
  title = {{Quantum information theory}},
  author = {Wilde, Mark M},
  year = {2013},
  publisher = {Cambridge university press}
}

@inproceedings{van2025entanglement,
  title={Entanglement routing over networks with time multiplexed repeaters},
  author={Van Milligen, Emily A and Jacobson, Eliana and Patil, Ashlesha and Vardoyan, Gayane and Towsley, Don and Guha, Saikat},
  booktitle={2025 IEEE International Conference on Quantum Computing and Engineering (QCE)},
  volume={1},
  pages={1170--1178},
  year={2025},
  organization={IEEE}
}

@INPROCEEDINGS{optimalqnt,
  author={Raghunadhan, Athira Kalavampara and De Andrade, Matheus Guedes and Towsley, Don and Dey, Indrakshi and Kilper, Daniel and Marchetti, Nicola},
  booktitle={ICC 2026 - IEEE International Conference on Communications}, 
  title={Measurement Strategies and Estimation Precision in Quantum Network Tomography}, 
  year={2026},
  volume={},
  number={},
  pages={1-6},
  doi={10.1109/ICC59461.2026.11588067}}

@misc{raghunadhan2026optimization,
      title={Learnability, Identifiability, and Monitor Placement in Quantum Network Tomography}, 
      author={Athira Kalavampara Raghunadhan and Matheus Guedes De Andrade and Don Towsley and Indrakshi Dey and Daniel Kilper and Nicola Marchetti},
      year={2026},
      eprint={2603.05777},
      archivePrefix={arXiv},
      primaryClass={quant-ph},
      url={https://arxiv.org/abs/2603.05777}, 
      note={Under review at {EPJ Quantum Technology}},
}

@inproceedings{de2023characterization,
  title={On the characterization of quantum flip stars with quantum network tomography},
  author={De Andrade, Matheus Guedes and Navas, Jake and Monta{\~n}o, In{\`e}s and Towsley, Don},
  booktitle={2023 IEEE International Conference on Quantum Computing and Engineering (QCE)},
  volume={1},
  pages={1260--1270},
  year={2023},
  organization={IEEE}
}

@misc{raghunadhan2026identifiabilityestimationprecisionquantum,
      title={Identifiability and Estimation Precision in Quantum Network Tomography with Imperfect {Bell}-State Measurements}, 
      author={Athira Kalavampara Raghunadhan and Matheus Guedes De Andrade and Don Towsley and Indrakshi Dey and Daniel Kilper and Nicola Marchetti},
      year={2026},
      eprint={2608.21692},
      archivePrefix={arXiv},
      primaryClass={quant-ph},
      url={https://arxiv.org/abs/2608.21692}, 
      note={Under review at {IEEE Networking Letters}},
}

@article{de2024quantum,
  title={Quantum network tomography},
  author={De Andrade, Matheus Guedes and Navas, Jake and Guha, Saikat and Monta{\~n}o, In{\`e}s and Raymer, Michael and Smith, Brian and Towsley, Don},
  journal={IEEE Network},
  volume={38},
  number={5},
  pages={114--122},
  year={2024},
  publisher={IEEE}
}

@inproceedings{de2022quantum,
  title={Quantum network tomography with multi-party state distribution},
  author={De Andrade, Matheus Guedes and Diaz, Jaime and Navas, Jake and Guha, Saikat and Monta{\~n}o, In{\`e}s and Smith, Brian and Raymer, Michael and Towsley, Don},
  booktitle={2022 IEEE International Conference on Quantum Computing and Engineering (QCE)},
  pages={400--409},
  year={2022},
  organization={IEEE}
}

@article{de2024analysis,
  title={On the analysis of quantum repeater chains with sequential swaps},
  author={De Andrade, Matheus Guedes and Van Milligen, Emily A and Bacciottini, Leonardo and Chandra, Aparimit and Pouryousef, Shahrooz and Panigrahy, Nitish K and Vardoyan, Gayane and Towsley, Don},
  journal={arXiv preprint arXiv:2405.18252},
  year={2024}
}

@article{sen2005entanglement,
  title={Entanglement swapping of noisy states: A kind of superadditivity in nonclassicality},
  author={Sen, Aditi and Sen, Ujjwal and Brukner, {\v{C}}aslav and Bu{\v{z}}ek, Vladim{\'\i}r and {\.Z}ukowski, Marek},
  journal={Physical Review A—Atomic, Molecular, and Optical Physics},
  volume={72},
  number={4},
  pages={042310},
  year={2005},
  publisher={APS}
}

@article{wang2025quantum,
  title={Quantum network tomography for general topology with {spam} errors},
  author={Wang, Xuchuang and De Andrade, Matheus Guedes and Avis, Guus and Chen, Yu-Zhen Janice and Hajiesmaili, Mohammad and Towsley, Don},
  journal={arXiv preprint arXiv:2511.01074},
  year={2025}
}

@book{bondy2008graph,
  author    = {J. A. Bondy and U. S. R. Murty},
  title     = {Graph Theory},
  series    = {Graduate Texts in Mathematics},
  volume    = {244},
  publisher = {Springer},
  year      = {2008}
}

@article{PhysRevA.80.042330,
  title = {Geometry of generalized depolarizing channels},
  author = {Burrell, Christian K.},
  journal = {Phys. Rev. A},
  volume = {80},
  issue = {4},
  pages = {042330},
  numpages = {10},
  year = {2009},
  month = Oct,
  publisher = {American Physical Society},
  doi = {10.1103/PhysRevA.80.042330}
}

@inproceedings{werner2,
author = {Vikram Verma and Hari Prakash},
booktitle = {12th International Conference on Fiber Optics and Photonics},
journal = {12th International Conference on Fiber Optics and Photonics},
pages = {S5A.82},
publisher = {Optica Publishing Group},
title = {Quantum Teleportation of Single Qubit Mixed Information using {Werner}-Like State as Resource},
year = {2014},
doi = {10.1364/PHOTONICS.2014.S5A.82},
}

@article{qfim,
  title = {Quantum {Fisher} information matrix and multiparameter estimation},
  volume = {53},
  issn = {1751-8121},
  doi = {10.1088/1751-8121/ab5d4d},
  number = {2},
  journal = {Journal of Physics A: Mathematical and Theoretical},
  publisher = {IOP Publishing},
  author = {Liu, Jing and Yuan, Haidong and Lu, Xiao-Ming and Wang, Xiaoguang},
  year = {2019},
  month = dec,
  pages = {023001}
}

@article{yu2022quantum,
  title={Quantum {Fisher} information measurement and verification of the quantum {Cram{\'e}r}--{Rao} bound in a solid-state qubit},
  author={Yu, Min and Liu, Yu and Yang, Pengcheng and Gong, Musang and Cao, Qingyun and Zhang, Shaoliang and Liu, Haibin and Heyl, Markus and Ozawa, Tomoki and Goldman, Nathan and others},
  journal={npj Quantum Information},
  volume={8},
  number={1},
  pages={56},
  year={2022},
  publisher={Nature Publishing Group UK London}
}

@article{werner1989quantum,
  author    = {Werner, Reinhard F.},
  title     = {Quantum States with {Einstein-Podolsky-Rosen}
               Correlations Admitting a Hidden-Variable Model},
  journal   = {Physical Review A},
  volume    = {40},
  number    = {8},
  pages     = {4277--4281},
  year      = {1989},
  publisher = {American Physical Society},
  doi       = {10.1103/PhysRevA.40.4277}
}

@article{rothenberg1971identification,
  author    = {Rothenberg, Thomas J.},
  title     = {Identification in Parametric Models},
  journal   = {Econometrica},
  volume    = {39},
  number    = {3},
  pages     = {577--591},
  year      = {1971},
  publisher = {The Econometric Society},
  doi       = {10.2307/1913267}
}

@book{kay1993fundamentals,
  author    = {Kay, Steven M.},
  title     = {Fundamentals of Statistical Signal Processing,
               Volume I: Estimation Theory},
  publisher = {Prentice Hall},
  address   = {Upper Saddle River, NJ},
  year      = {1993},
  isbn      = {9780133457117}
}

@book{he2021network,
  title={Network tomography: identifiability, measurement design, and network state inference},
  author={He, Ting and Ma, Liang and Swami, Ananthram and Towsley, Don},
  year={2021},
  publisher={Cambridge University Press}
}

@article{rozpedek2018parameter,
  title   = {Parameter regimes for a single sequential
             quantum repeater},
  author  = {Rozp{\k{e}}dek, Filip and
             Goodenough, Kenneth and
             Ribeiro, J{\'e}r{\'e}my and
             Kalb, Norbert and
             Vivoli, Valentina Caprara and
             Reiserer, Andreas and
             Hanson, Ronald and
             Wehner, Stephanie and
             Elkouss, David},
  journal = {Quantum Science and Technology},
  volume  = {3},
  number  = {3},
  pages   = {034002},
  year    = {2018},
  doi     = {10.1088/2058-9565/aab31b}
}

@article{jones2016design,
  title   = {Design and analysis of communication
             protocols for quantum repeater networks},
  author  = {Jones, Cody and
             Kim, Danny and
             Rakher, Matthew T. and
             Kwiat, Paul G. and
             Ladd, Thaddeus D.},
  journal = {New Journal of Physics},
  volume  = {18},
  number  = {8},
  pages   = {083015},
  year    = {2016},
  doi     = {10.1088/1367-2630/18/8/083015}
}

@article{pouryousef2024resource,
  author  = {Pouryousef, Shahrooz and Shapourian, Hassan
             and Shabani, Alireza and Kompella, Ramana
             and Towsley, Don},
  title   = {Resource Placement for Rate and Fidelity
             Maximization in Quantum Networks},
  journal = {IEEE Transactions on Quantum Engineering},
  volume  = {5},
  pages   = {1--16},
  year    = {2024},
  doi     = {10.1109/TQE.2024.3432390}
}

@misc{pouryousef2024surfnet,
  author       = {Pouryousef, Shahrooz},
  title        = {{SURFnet} Topology Dataset},
  year         = {2024},
  howpublished = {GitHub repository},
  url          = {https://github.com/pooryousefshahrooz/q_net_planning/tree/main/SURFnet}
}

@article{castro2004,
  author  = {Castro, Rui and Coates, Mark and
             Liang, Gang and Nowak, Robert and Yu, Bin},
  title   = {Network Tomography: Recent Developments},
  journal = {Statistical Science},
  volume  = {19},
  number  = {3},
  pages   = {499--517},
  year    = {2004},
  doi     = {10.1214/088342304000000422}
}

@inproceedings{ma2013identifiability,
  author    = {Ma, Liang and He, Ting and
               Leung, Kin K. and Swami, Ananthram
               and Towsley, Don},
  title     = {Identifiability of Link Metrics Based
               on End-to-End Path Measurements},
  booktitle = {Proceedings of the 2013 Internet
               Measurement Conference},
  pages     = {391--404},
  year      = {2013},
  publisher = {ACM},
  doi       = {10.1145/2504730.2504738}
}

@article{ma2014identifiability,
  author  = {Ma, Liang and He, Ting and
             Leung, Kin K. and Swami, Ananthram
             and Towsley, Don},
  title   = {Inferring Link Metrics From End-to-End
             Path Measurements: Identifiability
             and Monitor Placement},
  journal = {IEEE/ACM Transactions on Networking},
  volume  = {22},
  number  = {4},
  pages   = {1351--1368},
  year    = {2014},
  doi     = {10.1109/TNET.2014.2328668}
}

@article{briegel1998,
  author  = {Briegel, H.-J. and D{\"u}r, W. and
             Cirac, J. I. and Zoller, P.},
  title   = {Quantum Repeaters: The Role of Imperfect
             Local Operations in Quantum Communication},
  journal = {Physical Review Letters},
  volume  = {81},
  number  = {26},
  pages   = {5932--5935},
  year    = {1998},
  doi     = {10.1103/PhysRevLett.81.5932}
}

@article{dur1999,
  author  = {D{\"u}r, W. and Briegel, H.-J. and
             Cirac, J. I. and Zoller, P.},
  title   = {Quantum Repeaters Based on
             Entanglement Purification},
  journal = {Physical Review A},
  volume  = {59},
  number  = {1},
  pages   = {169--181},
  year    = {1999},
  doi     = {10.1103/PhysRevA.59.169}
}

@article{navas2026loss,
  author  = {Navas, Jake and Brewer, Jaden and Diaz, Jaime
             and De Andrade, Matheus Guedes and
             Towsley, Don and Montaño, Ines},
  title   = {Loss Tomography for Quantum Networks},
  journal = {IEEE Internet Computing},
  volume  = {30},
  number  = {2},
  pages   = {7--15},
  year    = {2026},
  doi     = {10.1109/MIC.2026.3673916}
}

@article{coutinho2022robustness,
  author  = {Coutinho, Bruno C. and Munro, William J.
             and Nemoto, Kae and Omar, Yasser},
  title   = {Robustness of Noisy Quantum Networks},
  journal = {Communications Physics},
  volume  = {5},
  number  = {1},
  pages   = {105},
  year    = {2022},
  doi     = {10.1038/s42005-022-00866-7}
}

@article{wehner2018,
  author  = {Wehner, Stephanie and Elkouss, David
             and Hanson, Ronald},
  title   = {Quantum Internet: A Vision for the Road Ahead},
  journal = {Science},
  volume  = {362},
  number  = {6412},
  pages   = {eaam9288},
  year    = {2018},
  doi     = {10.1126/science.aam9288}
}

@article{helsen2023benchmarking,
  author  = {Helsen, Jonas and Wehner, Stephanie},
  title   = {A Benchmarking Procedure for Quantum Networks},
  journal = {npj Quantum Information},
  volume  = {9},
  number  = {1},
  pages   = {17},
  year    = {2023},
  doi     = {10.1038/s41534-022-00628-x}
}

@inproceedings{ma2014monitor,
  author    = {Ma, Liang and He, Ting and
               Leung, Kin K. and Swami, Ananthram
               and Towsley, Don},
  title     = {Monitor Placement for Maximal
               Identifiability in Network Tomography},
  booktitle = {IEEE INFOCOM 2014 - IEEE Conference
               on Computer Communications},
  pages     = {1447--1455},
  year      = {2014},
  doi       = {10.1109/INFOCOM.2014.6848079}
}

@article{li2021cutoffs,
  author  = {Li, Boxi and Coopmans, Tim and Elkouss, David},
  title   = {Efficient Optimization of Cutoffs in
             Quantum Repeater Chains},
  journal = {IEEE Transactions on Quantum Engineering},
  volume  = {2},
  year    = {2021},
  doi     = {10.1109/TQE.2021.3099003}
}

@article{mantri2025repeaters,
  author  = {Mantri, Prateek and Goodenough, Kenneth
             and Towsley, Don},
  title   = {Comparing One- and Two-Way Quantum
             Repeater Architectures},
  journal = {Communications Physics},
  volume  = {8},
  pages   = {300},
  year    = {2025},
  doi     = {10.1038/s42005-025-02222-x}
}

@article{pant2019routing,
  author  = {Pant, Mihir and Krovi, Hari and
             Towsley, Don and Tassiulas, Leandros and
             Jiang, Liang and Basu, Prithwish and
             Englund, Dirk and Guha, Saikat},
  title   = {Routing Entanglement in the Quantum Internet},
  journal = {npj Quantum Information},
  volume  = {5},
  number  = {1},
  pages   = {25},
  year    = {2019},
  doi     = {10.1038/s41534-019-0139-x}
}

@article{kumar2025routing,
  author  = {Kumar, Vinay and Cicconetti, Claudio and
             Conti, Marco and Passarella, Andrea},
  title   = {Routing in Quantum Networks with
             End-to-End Knowledge},
  journal = {IET Quantum Communication},
  volume  = {6},
  number  = {1},
  pages   = {e70000},
  year    = {2025},
  doi     = {10.1049/qtc2.70000}
}

@article{vardi1996,
  author  = {Vardi, Yehuda},
  title   = {Network Tomography: Estimating
             Source-Destination Traffic Intensities
             from Link Data},
  journal = {Journal of the American Statistical Association},
  volume  = {91},
  number  = {433},
  pages   = {365--377},
  year    = {1996},
  doi     = {10.1080/01621459.1996.10476697}
}

@article{pirandola2017limits,
  author = {Pirandola, Stefano and Laurenza, Riccardo and Ottaviani, Carlo and Banchi, Leonardo},
  title = {Fundamental Limits of Repeaterless Quantum Communications},
  journal = {Nature Communications},
  year = {2017},
  volume = {8},
  pages = {15043},
  doi = {10.1038/ncomms15043}
}

@article{braunstein1994statistical,
  author = {Braunstein, Samuel L. and Caves, Carlton M.},
  title = {Statistical Distance and the Geometry of Quantum States},
  journal = {Physical Review Letters},
  year = {1994},
  volume = {72},
  number = {22},
  pages = {3439--3443},
  doi = {10.1103/PhysRevLett.72.3439}
}

@article{helstrom1967minimum,
  author = {Helstrom, Carl W.},
  title = {Minimum Mean-Squared Error of Estimates in Quantum Statistics},
  journal = {Physics Letters A},
  year = {1967},
  volume = {25},
  number = {2},
  pages = {101--102},
  doi = {10.1016/0375-9601(67)90366-0}
}

\end{document}